\documentclass[a4paper,11pt]{article}
\usepackage{jheppub}

\usepackage{tikz}
\usepackage{cancel}
\usepackage{graphicx}
\usepackage{xcolor}

\graphicspath{{figures/}}
\usetikzlibrary{decorations.pathmorphing,arrows.meta,calc}

\title{On the NLL evolution of QCD fragmentation functions with generalised kinematic cut-offs}
\author{Mrinal Dasgupta} 
\author{and Alexander Fraley}

\emailAdd{mrinal.dasgupta@manchester.ac.uk}
\emailAdd{alexander.fraley@postgrad.manchester.ac.uk}

\affiliation{Department of Physics \& Astronomy, University of Manchester,\\
Manchester M13 9PL, United Kingdom}

\abstract{%
We study time-like collinear parton evolution in QCD by defining fragmentation functions (FFs) with a collinear cut-off regularisation, as applicable to final-state jets. In previous literature it has been established that the evolution of FFs defined with a transverse momentum cut-off coincides with strict NLO DGLAP evolution for $\overline{\text{MS}}$ FFs up to next-to-leading logarithmic accuracy (NLL), while for an angular cut-off the resummed result can instead be expressed in terms of a modified anomalous dimension relative to NLO DGLAP. Here we consider a cut-off on a family of kinematic variables $v(\alpha,\beta)$, where $\alpha$ and $\beta$ are generalised-angularity-inspired exponents on energy and angle. This family covers FFs obtained with a cut-off on a generalised $k_t$ measure, with transverse momentum and angle being special cases. Through an analytic calculation in the non-singlet channel we show that only boost-invariant cut-off definitions coincide with the $\overline{\text{MS}}$ case. We then generalise our findings to all branching channels and confirm our expectations by comparison to numerical fixed-order results from \textsc{Event2}. We also derive NLL resummed results, highlighting multiple alternative forms, and compare to results from a toy parton shower.

}

\begin{document}
\maketitle

\section{Introduction}
\label{sec:intro}
The theoretical understanding of QCD radiation plays a key role in our ability to make accurate predictions for particle colliders such as the LHC. Over the past decade there have been significant developments in many aspects of QCD, driven mainly by collider applications, with two notable examples being the study of jets and their substructure~\cite{Abdesselam:2010,Altheimer:2011,Altheimer:2012,Adams:2013,Marzani:2019hun}, and developments in parton shower accuracy~\cite{Dasgupta:2018,Dasgupta:2020,Hamilton:2020,Karlberg:2021,Hamilton:2021,vanBeekveld:2022,vanBeekveld:2022all,vanBeekveld:2023,vanBeekveld:2023framework,Bewick:2019,Bewick:2021,Nagy:2020a,Nagy:2020b,Forshaw:2020,Forshaw:2020improvements,Holguin:2026,Herren:2022,Hoche:2024,Preuss:2024,Helliwell:2025,vanBeekveld:2024NNLL,FerrarioRavasio:2023}. 
Underlying such progress has been a deeper understanding of the all-order properties of QCD radiation and their consistent implementation into collider tools such as taggers and groomers or parton shower algorithms.

One particularly interesting aspect of jets is their dependence on the jet radius $R$ \cite{Dasgupta:2007wa}. This $R$ dependence is parametrically different depending on whether the radiation originates in the perturbative region, comes from soft emissions near the non-perturbative boundary, or originates elsewhere through the underlying event or pile-up and contaminates the jet under study. Understanding the radius dependence of various effects allows for optimal $R$ definitions for any given collider study.

On the perturbative side, emissions outside the jet typically impact the jet's energy, or equivalently its transverse momentum,
through terms varying as $\left(\alpha_s \ln R^2 \right)^n$ and subleading logarithmic terms, which become important for $R \ll 1$. Small-$R$ jets thus probe the collinear structure of QCD radiation, and their accurate description requires the resummation of these logarithmically enhanced terms to all perturbative orders. A leading-logarithmic (or equivalently single-logarithmic) framework for resumming large logarithms across a wide range of ``microjet'' observables was developed in Ref.~\cite{Dasgupta:2014yra}.

One particular observable that has received wider  attention is the inclusive microjet fragmentation function. For this observable, to leading logarithmic (i.e.\ single-logarithmic) accuracy the resummation of large logarithms in the collinear cut-off $R$ is particularly simple~\cite{Dasgupta:2014yra,Kang:2016mcy,Dai:2016hzf} and follows a straightforward DGLAP equation with a leading-order evolution kernel that coincides with the standard $\overline{\text{MS}}$ one~\cite{Gribov:1972ri,Altarelli:1977zs,Dokshitzer:1977sg}. It was initially suggested~\cite{Kang:2016mcy} that next-to-leading logarithmic (NLL) accuracy, i.e.\ also resumming terms varying as $\alpha_s^n\ln^{n-1}R^2$, could be achieved by using the standard $\overline{\text{MS}}$ kernels at next-to-leading order in the same DGLAP equation. The correct solution, however, turned out to be more subtle.

Ref.~\cite{vanBeekveld:2024jnx} reported that NLL terms in the jet radius parameter were not straightforwardly captured by an NLO evolution equation of strict DGLAP form with the standard $\overline{\text{MS}}$  NLO time-like kernels. Instead, a modified equation with an NLO kernel that differed from $\overline{\text{MS}}$ DGLAP was obtained, where at NLO the modification to the kernel involved an additional term of the form $\alpha_s^2 (P_{ik} \ln z) \otimes P_{ji}$ for each NLO branching channel, where $P_{ij}$ denote leading-order splitting kernels. In the non-singlet channel this term is precisely the one responsible for the difference between the time-like and space-like $\overline{\text{MS}}$ NLO evolution kernels~\cite{Curci:1980uw}. Further, it was demonstrated that a pure DGLAP form could be recovered by replacing the jet scale $ER$, where $E$ is the energy of the parton that initiates the jet, with $zER$, where $z$ is the energy fraction of the observed jet. In Ref.~\cite{vanBeekveld:2024qxs} the results of this study were compared to a toy shower aiming to capture NLL terms for non-singlet fragmentation, and found to be in agreement up to formally uncontrolled subleading $\alpha_s^n \ln^{n-2} R^2$ corrections. Subsequently, for jets defined with an angular cut-off, Ref.~\cite{Lee:2024icn} argued, on the basis of an explicit two-loop calculation, that the factorisation formula of Ref.~\cite{Kang:2016mcy} does not hold beyond leading-logarithmic accuracy, and derived a new all-orders factorisation formula. In this factorisation the hard function still obeys the standard time-like DGLAP equation, while the jet function evolves with the same $\overline{\text{MS}}$ kernels but through a modified convolution. This formula was used in Ref.~\cite{Lee:2024tzc} to compute the jet energy spectrum in $e^+e^-$ annihilation at NLL. Although the evolution equations of Refs.~\cite{vanBeekveld:2024jnx} and~\cite{Lee:2024icn} are formulated differently, they agree at NLL accuracy. Ref.~\cite{Generet:2025vth} built on the new factorisation formula to derive an NNLL resummation for small-$R$ logarithms, i.e.\ capturing terms of the form $\alpha_s^n \ln^{n-2}R^2$. 

Small-$R$ jets are one example of a fragmentation function defined with a collinear cut-off rather than in the $\overline{\text{MS}}$ scheme. The cut-off replaces the collinear poles with logarithms of the cut-off, and how the fragmentation function then evolves depends on how the cut-off is defined. For a transverse momentum cut-off the fragmentation function follows $\overline{\text{MS}}$ DGLAP evolution at NLL accuracy, as found at fixed order for jets with \mbox{$k_t>\sqrt{y_\text{cut}}\,Q$}~\cite{vanBeekveld:2024jnx} and to all orders with a toy parton shower~\cite{vanBeekveld:2024qxs}, whereas for the angular cut-off of small-$R$ jets it does not.

In this paper we address a more general kinematic cut-off, on a variable with the energy and angle exponents of a generalised angularity~\cite{Larkoski:2014pca}, \mbox{$v_{ij}^2= \frac{\min(E_i,E_j)^{2\alpha} }{Q^{2\alpha}} \theta_{ij}^{2(1+\beta)}$}, which reduces to $\theta_{ij}^2$ when $\alpha=0,\beta=0$. For $\alpha=1, \beta=0$ we obtain $k_{t,ij,\min}^2/Q^2$, with the transverse momentum $k_{t,ij,\min}$ defined as in the studies of Refs.~\cite{vanBeekveld:2024jnx,vanBeekveld:2024qxs}. In both of these cases our results should reduce to those previously demonstrated for the small-$R$ and $k_{t,\min}$ variables. For the case $\beta=0$ our variable reduces to a cut on the generalised $k_t$ distance measure~\cite{Cacciari:2008gp,Cacciari:2011ma}. On the other hand, for $\alpha=1$ our cut is equivalent to one on $k_{t,\min} e^{-\beta |\eta|}$ where $k_{t,\min}$ and $\eta$ are the transverse momentum and pseudo-rapidity of the softer parton with respect to the harder parton direction. In the collinear DGLAP limit relevant to this work, our variable thus connects, via its $\beta$ dependence, to evolution variables used in parton shower evolution algorithms~\cite{Dasgupta:2020,Hamilton:2020}. The cut-off on such a variable at which a shower stops evolving acts as a collinear cut-off of the kind discussed above. 

This paper is organised as follows. We first carry out a fixed-order analytical calculation to order $\alpha_s^2$ in the non-singlet channel, with a cut on our generalised evolution variable, which isolates where the cut dependence comes from. We find that the correction to the standard $\overline{\text{MS}}$ kernel depends on the cut only through $\kappa=\alpha/(1+\beta)$, and is proportional to $1-\kappa$, which measures how the cut changes under a boost along the jet axis. The kernel is therefore the $\overline{\text{MS}}$ one only for boost-invariant cuts, $\kappa=1$, which include the $k_{t,\min}$ cut of Ref.~\cite{vanBeekveld:2024jnx}, and at $\kappa=0$ it reduces to the known small-$R$ kernel. In the non-singlet channel the two-loop kernel interpolates linearly between the time-like ($\kappa=1$) and space-like ($\kappa=0$) $\overline{\text{MS}}$ ones. We also carry out comparisons against numerical fixed-order studies from the program \textsc{Event2}~\cite{Catani:1996jh,Catani:1996vz}, for the full inclusive fragmentation function, which confirm our results and expectations in all three colour channels. We then resum the non-singlet jet fragmentation function to all orders at NLL accuracy, and write the result in three forms that agree at NLL: DGLAP evolution with a $\kappa$-dependent kernel; standard $\overline{\text{MS}}$ evolution from a jet scale multiplied by $z^{1-\kappa}$, which generalises the prescription of Ref.~\cite{vanBeekveld:2024jnx}; and $\overline{\text{MS}}$ evolution with a modified convolution, which at $\kappa=0$ is the evolution of the jet function of Ref.~\cite{Lee:2024icn}. We test our resummation in the non-singlet channel by comparing it to the output of a collinear toy shower~\cite{vanBeekveld:2024qxs}, finding good agreement. 

\section{Cut family and jet fragmentation functions}\label{sec:cut}
For concreteness we consider, as in Ref.~\cite{vanBeekveld:2024jnx}, $e^+e^- \to$ jets at centre-of-mass energy $Q$, with jets defined by the clustering procedure below, although we expect our results for the jet fragmentation function to hold in other processes as well. The cut variable $v_{ij}$ of the introduction, used as the jet measure below, provides a kinematic cut-off which regulates the standard collinear divergence associated with hadronic fragmentation functions. The resulting spectrum is therefore perturbatively calculable, with small values of the cut-off giving large logarithms requiring resummation. Addressing that resummation is the main subject of this paper.

 As for the case of Cambridge jets with small $y_{\text{cut}}$ \cite{Dokshitzer:1997in} examined in Ref.~\cite{vanBeekveld:2024jnx}, we consider pairs of proto-jets in order of increasing angular distance, and cluster a pair if and only if
\begin{equation}
v^2_{ij} = \frac{\min(E_i,E_j)^{2\alpha}}{Q^{2\alpha}}
\theta_{ij}^{2(1+\beta)} < \lambda^2,
\label{eq:cut}
\end{equation}
where $\theta_{ij}$ is the angle between $i$ and $j$. Since $\lambda\ll1$, we work throughout in the collinear limit, in which $\theta_{ij}^2$ can equally be read as $2(1-\cos\theta_{ij})$. Where the clustering fails we define the less energetic of $i$ and $j$ as a jet and remove it from the list of proto-jets. When a pair is clustered, their four-momenta are added. For $\alpha=1, \beta=0$ we recover the $k_t$ distance measure with $\sqrt{y_{\text{cut}}}=\lambda$, while for $\alpha=0, \beta=0$ we have an angular cut as for small-radius jets, with radius $R=\lambda$.
    
Raising both sides of eq.~\eqref{eq:cut} to the power $1/(1+\beta)$, with $1+\beta>0$, gives the equivalent condition
\begin{equation}
\frac{\min(E_i,E_j)^{2\kappa}}{Q^{2\kappa}}\,\theta_{ij}^{2}<\lambda^{2/(1+\beta)},\qquad
\kappa\equiv\frac{\alpha}{1+\beta}.
\label{eq:cut-kappa}
\end{equation}
Every clustering decision, and so every jet, is unchanged. The jets therefore depend on $\alpha$ and $\beta$ only through $\kappa$, and on $\lambda$ only through $\lambda^{1/(1+\beta)}$. The large logarithm is then $L\equiv\ln\bigl(1/\lambda^{2/(1+\beta)}\bigr)$. We write all our results in terms of $\kappa$, and from here on write $v_{ij}^2$ for the left-hand side of eq.~\eqref{eq:cut-kappa} and $\lambda$ for its cut value $\lambda^{1/(1+\beta)}$, so that $L=\ln(1/\lambda^2)$. The angular cut is $\kappa=0$ and the $k_t$ cut is $\kappa=1$.

The property of the cut that determines the form of our results is how it transforms under a boost along the jet axis. Consider the collinear splitting of a parton of energy $E_P$ into partons $i$ and $j$, with energy fractions $\xi$ and $1-\xi$ and transverse momentum $k_t=\xi(1-\xi)E_P\theta_{ij}$ relative to the parent. Eq.~\eqref{eq:cut-kappa} says that the splitting is resolved, rather than clustered, when
\begin{equation}
k_t>k_t^{\rm cut}\equiv\lambda Q\left(\frac{E_P}{Q}\right)^{1-\kappa}\frac{\xi(1-\xi)}{\min(\xi,1-\xi)^{\kappa}}.
\label{eq:cut-kt}
\end{equation}
A boost along the jet axis at fixed $Q$ multiplies $E_P$ by $e^{\eta}$ and leaves $\xi$ and $k_t$ unchanged. The probability of a collinear splitting depends only on $\xi$ and $k_t$, so the boost maps a splitting onto the same splitting, with the same probability, in a parent of different energy. What the boost changes is whether the splitting is resolved: $k_t^{\rm cut}$ is proportional to $E_P^{1-\kappa}$, so it scales as $e^{(1-\kappa)\eta}$, and we call $1-\kappa$ the boost weight of the cut. Within this family, the cut is boost invariant only for $\kappa=1$, the $k_t$ cut.

Having introduced our cut family, we now turn to the fragmentation functions  for the resulting microjets, i.e.\ jets defined with a small value of the cut-off $\lambda \ll 1$.
We follow the notation of Ref.~\cite{vanBeekveld:2024jnx} and write 
the inclusive differential cross section for a jet of energy fraction $x$ (up to power corrections in $\lambda$) as
 \begin{equation}
     \frac{1}{\sigma_0}\frac{d\sigma^{\mathrm{jet}}}{dx}
     = \sum_{i\in\{q,\bar q,g\}} \int_x^1 \frac{d\xi}{\xi}\,
       C_i^{\mathrm{jet}}(\xi,\mu,Q)\,
       D_i^{\mathrm{jet}}\!\left(\tfrac{x}{\xi},\mu,\mu_J\right),
 \label{eq:factorisation}
 \end{equation}
 where $\mu_J=E\lambda$ is the scale set by the collinear cut-off that defines the microjet boundary, $E\equiv Q/2$ is the energy of each initiating parton at leading order, in the centre-of-mass frame, with respect to which energy fractions such as $x$ are measured, and $\sigma_0$ is the Born cross section. In what follows we choose $\mu=E$, so that the evolution from $\mu_J$ to $\mu$ spans $\ln(\mu^2/\mu_J^2)=\ln(E^2/\mu_J^2)=\ln(1/\lambda^2)=L$.
 
 The jet fragmentation function $D_i^{\mathrm{jet}}$ evolves  via a DGLAP-like equation,
 \begin{equation}
     \frac{d}{d\ln\mu^2}\, D_k^{\mathrm{jet}}(z,\mu,\mu_J)
     = \sum_i \int_z^1 \frac{d\xi}{\xi}\,
       P_{ik}\!\left(\tfrac{z}{\xi} ,\mu,\mu_J\right)\,
       D_i^{\mathrm{jet}}(\xi,\mu,\mu_J).
 \label{eq:DGLAP}
 \end{equation}
 We expand perturbatively using the notation
 \begin{equation}
 \begin{aligned}
     D_i^{\mathrm{jet}}(z,\mu,\mu_J) &= \delta(1-z) + \bar\alpha_s(\mu^2)\, D_i^{\mathrm{jet}(0)}(z,\mu,\mu_J) +\cdots,\\
     P_{ik}(z,\mu,\mu_J) &= \bar\alpha_s(\mu^2)\, P_{ik}^{(0)}(z) + \bar\alpha_s^2(\mu^2)\, P_{ik}^{(1)}(z,\mu,\mu_J) + \cdots,
 \end{aligned}
 \end{equation}
 with $\bar\alpha_s \equiv \alpha_s/(2\pi)$.

 \subsection{Fixed-order calculations}
 \label{sec:fixedorder}
At order $\alpha_s$ we obtain the coefficient functions, the leading-order kernels and the boundary terms at $\mu_J$ for quark and gluon jets (Sec.~\ref{sec:lo}). At order $\alpha_s^2$ we compute the $C_F^2$ part of the non-singlet jet fragmentation function (Sec.~\ref{sec:nlo-considerations}). This fixes how the NLO kernel depends on $\kappa$ in that channel, and we then extend the result to the other channels. In Sec.~\ref{sec:event2} we test the order-$\alpha_s^2$ expansion of the resulting NLL prediction for the full jet fragmentation function against the NLO program \textsc{Event2}~\cite{Catani:1996jh,Catani:1996vz}, in all three colour channels.

\subsubsection{Order \texorpdfstring{$\alpha_s$}{alpha_s}: DGLAP form and boundary terms}
\label{sec:lo}
At order $\alpha_s$ the quark-initiated contribution is
\begin{equation}
 \label{eq:LO}
 \frac{1}{\sigma_0} \frac{d\sigma^{q,\text{jet}}}{dx} = \delta(1-x) \, + \bar{\alpha}_s  \left (P^{(0)}_{qq}(x)+P^{(0)}_{gq}(x) \right) L+\mathcal{O}(\bar\alpha_s L^0),
\end{equation}
where the $P^{(0)}$ are the regularised leading-order DGLAP splitting functions. This is eqs.~\eqref{eq:factorisation} and~\eqref{eq:DGLAP} at $\mu=E$, $\mu_J = E \lambda$: at leading-logarithmic accuracy the jet fragmentation function obeys DGLAP evolution with the standard leading-order $\overline{\text{MS}}$ kernels, for every cut in the family.

For NLL accuracy two order-$\alpha_s$ constants are also needed: the coefficient functions $C_i^{\text{jet}}$ at the hard scale and the boundary terms $D_i^{\text{jet}}(z,\mu_J,\mu_J)$ at the jet scale. To this order the coefficient functions do not depend on the jet definition and coincide with the standard $\overline{\text{MS}}$ coefficient functions for fragmentation~\cite{Altarelli:1979kv}. 
Writing
\begin{equation}
\label{eq:coeffexp}
C_i^{\mathrm{jet}}(z,\mu,Q)
= \delta(1-z) \delta_{iq/\bar{q}}
+ \bar\alpha_s(\mu^2)\, C_i^{\mathrm{jet}(0)}(z,\mu,Q)
+ \mathcal{O}(\alpha_s^2),
\end{equation}
we have
\begin{multline}
\label{eq:cquark}
C_q^{\mathrm{jet}(0)}(z,E,Q)
= C_F(1+z^2)\left(\frac{\ln(1-z)}{1-z}\right)_+
- C_F\left(\frac{3}{2}-2(1+z^2)\ln 2\right)\left(\frac{1}{1-z}\right)_+ \\
+ \frac{C_F}{2}\left(5-3z+4\frac{1+z^2}{1-z}\ln z\right)
- C_F\left(\frac{9}{2}-\frac{2}{3}\pi^2-3\ln 2\right)\delta(1-z),
\end{multline}
\begin{align}
C_{\bar q}^{\mathrm{jet}(0)}(z,E,Q)
&= C_q^{\mathrm{jet}(0)}(z,E,Q), \\
C_g^{\mathrm{jet}(0)}(z,E,Q)
&= 2C_F\frac{2-2z+z^2}{z}
\left(\ln(1-z)+2\ln z+2\ln 2\right).
\end{align}
with $[f]_+$ the standard plus distribution.

At this order only the boundary terms $D_i^{\mathrm{jet}(0)}(z,\mu_J,\mu_J)$ depend on $\kappa$. With
\begin{equation}
w(z;\, \kappa) = \ln\bigl(z(1-z)\bigr) + \kappa\,
              \ln\!\frac{2}{\min(z,\, 1-z)},
\label{eq:w-pq}
\end{equation}
and the unregularised LO kernels ${p_{qq}=C_F(1+z^2)/(1-z)}$ and ${p_{gq}=C_F(1+(1-z)^2)/z}$, we find
\begin{equation}
\label{eq:DqBC-general}
\begin{aligned}
D_{\bar{q}}^{\mathrm{jet}(0)}(z,E \lambda,E \lambda;\kappa) = D_{q}^{\mathrm{jet}(0)}(z,E \lambda,E \lambda;\kappa) ={}&
  -2\,\bigl[ p_{qq}(z)\, w(z;\, \kappa)\bigr]_+
  -2\,p_{gq}(z)\, w(z;\, \kappa)\\
  &- C_F + \frac{C_F}{2} \delta(1-z),
\end{aligned}
\end{equation}
The boundary term is linear in $\kappa$ and interpolates between the known small-$R$ ($\kappa=0$) and $k_t$ ($\kappa=1$) results, eqs.~(2.6) and (3.4) of Ref.~\cite{vanBeekveld:2024jnx}. The $\kappa$-dependent part of the quark term has a simple origin: a single emission that leaves the quark with energy fraction $z$ is resolved when $\bigl(\min(z,1-z)/2\bigr)^{2\kappa}\theta^2>\lambda^2$, so compared with an angular cut the energy factor shortens its range in $\ln\theta^2$ by $2\kappa\ln\bigl(2/\min(z,1-z)\bigr)$.

For gluon jets the boundary term contains the same $w(z;\kappa)$, with $p_{gg}$ and $p_{qg}$, but different constant and $\delta(1-z)$ terms. It is also linear in $\kappa$, so it interpolates in the same way between eqs.~(2.8) and (3.6) of Ref.~\cite{vanBeekveld:2024jnx}:
\begin{equation}
\label{eq:generalD}
D_{g}^{\text{jet}(0)}(z,E \lambda,E \lambda;\kappa) = (1-\kappa)\, D_{g}^{\text{jet}(0)}(z,E \lambda,E \lambda;0)+\kappa\,  D_{g}^{\text{jet}(0)}(z,E \lambda,E \lambda;1).
\end{equation}

\subsubsection{Order \texorpdfstring{$\alpha_s^2$}{alpha_s^2}: isolating the \texorpdfstring{$\kappa$}{kappa} dependence of the kernel}
\label{sec:nlo-considerations}

To obtain the order-$\alpha_s^2$ contribution at NLL accuracy, one needs the evolution kernels to order $\alpha_s^2$, and at this order they also depend on $\kappa$. We compute this dependence in the abelian $C_F^2$ part of the non-singlet channel, at $x\neq1$; the $\delta(1-x)$ term then follows from the sum rules, as usual. For an angular cut ($\kappa=0$) the NLO kernel is known from Ref.~\cite{vanBeekveld:2024jnx},
\begin{equation}
P^{(1)}_{\rm NS}\big|_{\kappa=0}=P^{(1),\mathrm{AP}}_{\rm NS}-\delta P^{(1)},\qquad
\delta P^{(1)}=\bigl(2\ln z\,P^{(0)}_{qq}\bigr)\otimes P^{(0)}_{qq},
\label{eq:deltaP1}
\end{equation}
where $(f\otimes g)(x)=\int_x^1(d\xi/\xi)\,f(\xi)\,g(x/\xi)$ and $P^{(1),\mathrm{AP}}_{\rm NS}$ is the standard time-like $\overline{\text{MS}}$ two-loop kernel. We show that a cut with general $\kappa$ adds $\kappa\,\delta P^{(1)}$ to this kernel, so that the kernel differs from the $\overline{\text{MS}}$ one by $(\kappa-1)\,\delta P^{(1)}$ and coincides with it only for boost-invariant cuts ($\kappa=1$), such as the $k_t$ cut. As we shall see, this term originates from the region where the two emissions are strongly ordered in angle. There the narrower (i.e.\ smaller-angle) gluon is tested against the cut with the energy its parent has left after the wider emission, whereas an iteration of the order-$\alpha_s$ calculation would test it with the parent's full energy. 

At order $\alpha_s^2$, working to NLL accuracy, fragmentation functions can be computed using the triple-collinear splitting functions $P_{1\to3}$~\cite{Catani:1999ss,Catani:1998nv} and the one-loop corrections to a collinear emission~\cite{Sborlini:2013jba}. The $C_F^2$ part of $P_{1\to3}$, relevant to the non-singlet contribution from a quark jet, comes from the abelian part of $q\to qgg$, with two gluons in the final state, and from the interference between identical quarks in $q\to qq\bar q$, whose colour factor $C_F(C_F-C_A/2)$ has a $C_F^2$ part. In addition there are one-real-one-virtual corrections. 

It proves helpful to separate genuine NLL contributions originating in the triple-collinear limit from the contributions associated with the iteration of $1 \to 2$ splittings.   
To this end we organise the calculation, to NLL accuracy, as 
\begin{multline}
\label{eq:nlo}
\frac{1}{\sigma_0}\frac{d\sigma^{q,\text{jet},\mathrm{NS},C_F^2}}{dx}
=\underbrace{\int d\Phi_3\,\bigl(P_{1\to3}-P_{1\to3}^{\text{s-o}}\bigr)\,\mathcal{O}}_{\text{triple-collinear}}
+\underbrace{\int d\Phi_3\,P_{1\to3}^{\text{s-o}}\,\mathcal{O}-\int d\Phi_2^2\,P_{1\to2}^2\,\mathcal{O}+\mathcal{V}_1}_{d\text{-dimensional remainder}}\\
+\underbrace{\int d\Phi_2^2\,P_{1\to2}^2\,\mathcal{O}}_{\text{iterated}}+\mathcal{V}_0,
\end{multline}
where $P_{1\to3}^{\text{s-o}}$ is the limit of $P_{1\to3}$ in which the two emissions are strongly ordered in angle, and $P_{1\to2}^2$ is the iterated $1\to 2$ kernel on the iterated two-body phase space $d\Phi_2^2$; $\mathcal{O}(x,z_i,\theta_{ij},\lambda)$ encodes the observable dependence and in particular sets $x$, the energy fraction of the jet containing the quark, according to which emissions the cut resolves; and $\mathcal{V}_1$ and $\mathcal{V}_0$ are the one-loop virtual corrections to the collinear splitting itself~\cite{Sborlini:2013jba} and to the Born $q\bar q$ production accompanied by a collinear splitting, respectively. The triple-collinear term is the difference between $P_{1\to3}$ and its strongly ordered limit, both on the full triple-collinear phase space $d\Phi_3$. The $d$-dimensional remainder takes the difference between that limit and the iterated kernel, which sit on different phase spaces, and adds $\mathcal{V}_1$. The identical-quark term has no singularity when the emissions are strongly ordered in angle, so it lies entirely in the triple-collinear term. We work in $d=4-2\epsilon$ dimensions. 

Separated in this way the first line of eq.~\eqref{eq:nlo} contains pure NLL terms, from commensurate angle configurations and from the $d$-dimensional remainder. On the other hand the second line represents ingredients already encountered at leading-order and leading-logarithmic (LL) level. In particular $\mathcal{V}_0$ is process dependent and contributes to the coefficient function $C_q^{\mathrm{jet}(0)}$ in eq.~\eqref{eq:coeffexp}. Naively one may therefore expect that the second line corresponds to only an iteration of LL and the NLL interplay between the order $\alpha_s$ constant and LL resummation.

As we shall show, however, for $\kappa\neq0$, this iterated leading-order term produces an additional genuine NLL correction owing to the evolution kinematics. In particular this is the part where the $\kappa$ dependence matters, originating in a region where both emissions are collinear and strongly ordered in angle.  

\begin{figure}[t]
  \centering
  % Strongly-ordered double emission off the quark (Sec. 2.1.2). Energy fractions relative to E = Q/2.
  \begin{tikzpicture}[
    quark/.style={thick},
    gluon/.style={thick, decorate, decoration={coil, aspect=0.35, segment length=5pt, amplitude=2pt}},
    lab/.style={font=\small},
  ]
  % quark line along the jet axis
  \coordinate (in) at (0,0);
  \coordinate (v1) at (2.2,0);
  \coordinate (v2) at (5.0,0);
  \coordinate (out) at (8.2,0);
  \draw[quark, -{Stealth[length=5pt]}] (in) -- (1.25,0);
  \draw[quark] (1.2,0) -- (v1);
  \draw[quark, -{Stealth[length=5pt]}] (v1) -- (3.7,0);
  \draw[quark] (3.65,0) -- (v2);
  \draw[quark, -{Stealth[length=5pt]}] (v2) -- (6.8,0);
  \draw[quark] (6.75,0) -- (out);
  % gluons: g1 at the wider angle theta_1, g2 at the narrower angle theta_2
  \coordinate (g1) at ($(v1)+(34:3.3)$);
  \coordinate (g2) at ($(v2)+(14:3.3)$);
  \draw[gluon] (v1) -- (g1);
  \draw[gluon] (v2) -- (g2);
  % energy fractions, and the gluons' angles: both are measured from the final quark, so they are not drawn at the vertices
  \node[lab, anchor=east] at (in) {$q\,,\ 1$};
  \node[lab, anchor=south west, xshift=1pt] at (g1) {$g_1\,,\ 1-y_1\,,\ \theta_1$};
  \node[lab, anchor=west, xshift=2pt] at (g2) {$g_2\,,\ y_1(1-y_2)\,,\ \theta_2$};
  \node[lab, anchor=west] at (out) {$q\,,\ y_1 y_2$};
  \node[lab, below] at ($(v1)!0.3!(v2)$) {$q\,,\ y_1$};
\end{tikzpicture}
  \caption{Strongly-ordered double emission in the $C_F^2$ channel. The quark emits gluon $g_1$ at angle $\theta_1$ and then gluon $g_2$ at the smaller angle $\theta_2$, both measured from the direction of the final quark. Each line is labelled with its energy fraction relative to $E=Q/2$.}
  \label{fig:kinematics}
\end{figure}
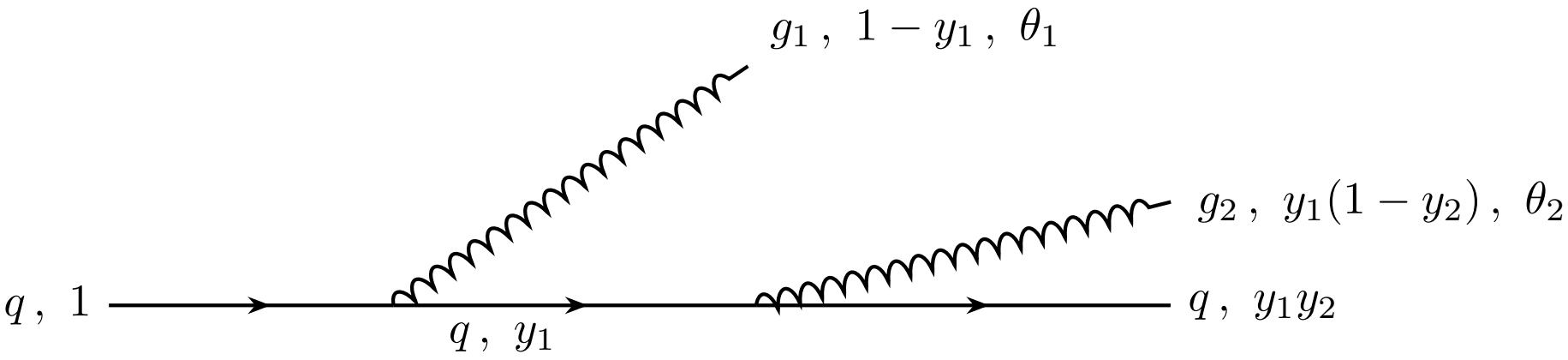

All other contributions, i.e.\ the terms on the first line of eq.~\eqref{eq:nlo}, are universal. They give the same NLL term, $L$ times a function of $x$, for every $\kappa$. In the triple-collinear term the subtraction removes the singularities where one emission is much narrower than the other and where either is soft, so the two emissions are at commensurate angles, and the logarithm comes from their common angle running down to the cut. In the $d$-dimensional remainder the two real-emission integrands differ only by a factor $y_1^{-2\epsilon}$ from the phase space, where $y_1$ is the energy fraction the quark keeps after the wider emission (Fig.~\ref{fig:kinematics}), so their difference survives only through the poles in $\epsilon$ from the soft and collinear singularities of the narrower emission, which cancel against $\mathcal{V}_1$; the logarithm comes from the angle of the wider emission running down to the cut. In both terms, to NLL accuracy, only $\lambda$ in the cut matters, not the order-one, energy-dependent factor in front of it, through which $\kappa$ enters. App.~\ref{app:nlo-details} shows this, evaluates the pieces, and checks that for the $k_t$ cut they combine with the term $\kappa\,\delta P^{(1)}$ derived below into the $\overline{\text{MS}}$ kernel. The dependence on $\kappa$ therefore sits entirely in the iterated term, on the second line of eq.~\eqref{eq:nlo}.

\paragraph{Iterated $1\to2$ splittings and evolution kinematics.} 

We now turn to the second line of eq.~\eqref{eq:nlo}, the iteration of two $1\to2$ splittings, which is where the $\kappa$ dependence of the kernel arises. However, the result is simply an iteration of leading-order ingredients only if the clustering conditions on the two emissions are those of the order-$\alpha_s$ calculation, and in general they are not.

For an angular cut ($\kappa=0$), as relevant for small-$R$ jets, the conditions for the two emissions to be resolved, encoded in $\mathcal{O}$, do simply factorise into those of the order-$\alpha_s$ calculation, for each emission, and the iteration of leading-order kernels brings nothing new to the NLO kernel. For $\kappa\neq0$, however, we shall see that these conditions do not factorise, and it is exactly this lack of factorisation that gives a new NLL term in the NLO kernel. We label the emissions as in Fig.~\ref{fig:kinematics}: the quark emits gluon 1 ($g_1$) at angle $\theta_1$ with energy fraction $1-y_1$, keeping $y_1$, and then gluon 2 ($g_2$) at angle $\theta_2$ with energy fraction $y_1(1-y_2)$, keeping $y_1y_2$. Both angles are measured with respect to the final quark. We write $z_i=E_i/E$ for the energy fractions of gluon 1, gluon 2 and the quark, so $z_1=1-y_1$, $z_2=y_1(1-y_2)$, $z_3=y_1y_2$.

The gluons are identical, and exchanging them exchanges $\theta_1$ and $\theta_2$, so we take $\theta_1>\theta_2$ and drop the $1/2!$ symmetry factor. With the upper bound $\theta_1^2<1$,\footnote{The exact choice of upper bound on angles impacts only terms related to the process-dependent coefficient function.} the iterated term, $\int d\Phi_2^2\,P_{1\to2}^2\,\mathcal{O}$ in eq.~\eqref{eq:nlo}, is
\begin{multline}
\label{eq:doublerealso}
\bar\alpha_s^2\int_0^1 dy_1\,dy_2
\int_0^1\frac{d\theta_1^2}{\theta_1^2}
\frac{d\theta_2^2}{\theta_2^2}
\Theta(\theta_1^2>\theta_2^2)\,
p_{qq}(y_1)\,p_{qq}(y_2)\,
\left[
\delta(x-y_1y_2)\,
\Theta_{o,o}
\right.
\\
\left.
+\delta(x-y_1)\,
\Theta_{o,i}
+\delta\bigl(x-1+y_1(1-y_2)\bigr)\,
\Theta_{i,o}
\right],
\end{multline}
where $\Theta_{o,o}$ selects configurations in which both gluons are resolved, that is, outside the quark jet; $\Theta_{o,i}$ those in which gluon 1 is resolved and gluon 2 is unresolved, clustered with the quark; and $\Theta_{i,o}$ the reverse.

Gluon 2 is tested first, against the quark. Gluon 1 is then tested against the quark jet: the quark alone if gluon 2 is resolved, the quark and gluon 2 if not. In the latter case, $\Theta_{o,i}$, the jet axis is tilted away from the quark by at most $\theta_2$. This matters only when $\theta_1$ and $\theta_2$ are commensurate and gluon 2 is inside the jet, a configuration that is beyond NLL. We therefore measure $\theta_1$ from the final quark throughout, as in the matrix element. Then, with the cut of eq.~\eqref{eq:cut-kappa},
\begin{equation}
\label{eq:Theta-oo-oi}
\begin{aligned}
\Theta_{o,o}&=\Theta\bigl(\min(1-y_1,\,y_1y_2)^{2\kappa}\,\theta_1^2>\lambda^2\bigr)\,\Theta\bigl(\min\bigl(y_1(1-y_2),\,y_1y_2\bigr)^{2\kappa}\,\theta_2^2>\lambda^2\bigr),\\
\Theta_{o,i}&=\Theta\bigl(\min(1-y_1,\,y_1)^{2\kappa}\,\theta_1^2>\lambda^2\bigr)\,\Theta\bigl(\min\bigl(y_1(1-y_2),\,y_1y_2\bigr)^{2\kappa}\,\theta_2^2<\lambda^2\bigr),\\
\Theta_{i,o}&=\Theta\bigl(\min(1-y_1,\,y_1y_2)^{2\kappa}\,\theta_1^2<\lambda^2\bigr)\,\Theta\bigl(\min\bigl(y_1(1-y_2),\,y_1y_2\bigr)^{2\kappa}\,\theta_2^2>\lambda^2\bigr),
\end{aligned}
\end{equation}
where we drop the factor $1/2$ from $E_i/Q=z_i/2$, a constant rescaling of $\lambda$ that cancels in the difference computed below.

As anticipated, the NLL contribution of the iterated term comes from the difference between these conditions and those of an iteration of the order-$\alpha_s$ calculation. We therefore write
\begin{equation}
\label{eq:Deltas}
\Delta_{a,b}=\Theta_{a,b}-\Theta_a(y_1,\theta_1)\,\Theta_b(y_2,\theta_2),
\end{equation}
with $a,b\in\{o,i\}$ labelling the three configurations of eq.~\eqref{eq:doublerealso}, where
\begin{equation}
\label{eq:Theta-LO}
\Theta_o(y,\theta)=\Theta\bigl(\min(1-y,\,y)^{2\kappa}\,\theta^2>\lambda^2\bigr),\qquad \Theta_i(y,\theta)=1-\Theta_o(y,\theta),
\end{equation}
are the conditions of the order-$\alpha_s$ calculation, for a single emission at angle $\theta$ from a parent with the full energy, which keeps energy fraction $y$. If the $\Delta_{a,b}$ vanished, eq.~\eqref{eq:doublerealso}, regularised in $d$ dimensions and combined with $\mathcal{V}_0$, would only iterate the order-$\alpha_s$ result: it would give the leading-logarithmic $\bar\alpha_s^2L^2$ term, and NLL terms from the interplay of order-$\alpha_s$ constants with the LL evolution.\footnote{To obtain these terms fully requires also considering matrix-element corrections to the collinear splittings, to account for non-collinear emissions entering the high-scale coefficient functions $C_i$.} The $\Delta_{a,b}$ do not vanish because the exact condition on gluon 2 carries the energy fraction $y_1$ that the quark keeps after emitting gluon 1: it contains $y_1\min(1-y_2,y_2)$ in place of $\min(1-y_2,y_2)$.
\paragraph{The NLL term.} In $\Delta_{o,o}$ and $\Delta_{o,i}$, the condition for gluon 2 to be resolved differs between the order-$\alpha_s$ calculation and the exact one by
\begin{equation}
\label{eq:Theta-strip}
\begin{aligned}
\Theta_{\rm strip}&\equiv\Theta\bigl(m^{2\kappa}\theta_2^2>\lambda^2\bigr)-\Theta\bigl((y_1\,m)^{2\kappa}\theta_2^2>\lambda^2\bigr)\\
&=\Theta\!\left(\frac{\lambda^2}{m^{2\kappa}}<\theta_2^2<\frac{\lambda^2}{(y_1\,m)^{2\kappa}}\right),
\end{aligned}
\end{equation}
with $m\equiv\min(1-y_2,y_2)$. This selects $\theta_2$ in a strip of width $\ln y_1^{-2\kappa}$ in $\ln\theta_2^2$, in which gluon 2 is resolved according to the order-$\alpha_s$ condition but clustered with the quark according to the exact one. To NLL accuracy, one can simplify the condition on gluon 1 and replace
\begin{equation}
\label{eq:Delta-NLL}
\Delta_{o,o}\to-\Theta(\theta_1^2>\lambda^2)\,\Theta_{\rm strip},\qquad \Delta_{o,i}\to+\Theta(\theta_1^2>\lambda^2)\,\Theta_{\rm strip},\qquad \Delta_{i,o}\to0.
\end{equation}
In $\Delta_{o,o}$ and $\Delta_{o,i}$ gluon 1 is still resolved, but its cut has lost its energy factor. That factor moves the boundary on $\theta_1$ by an $\mathcal{O}(1)$ factor. This matters only when $\theta_1$ is within an $\mathcal{O}(1)$ factor of $\lambda$, and then so is $\theta_2$, which lies between $\lambda/m^{\kappa}$ and $\theta_1$. With both angles held near $\lambda$ there is no logarithm of $\lambda$, so the energy factor contributes only beyond NLL. The difference $\Delta_{i,o}$ drops out for the same reason: both its terms need gluon 1 clustered and gluon 2 resolved, which holds both angles within $\mathcal{O}(1)$ factors of $\lambda$. The energy factor in gluon 1's cut becomes large as gluon 1 becomes soft, $y_1\to1$, but there the differences $\Delta_{a,b}$ of eq.~\eqref{eq:Deltas} vanish, so the $y_1$ integral stays finite.

Inserting eq.~\eqref{eq:Delta-NLL} into eq.~\eqref{eq:doublerealso} gives the difference from the factorised result,
\begin{align}
\delta \mathcal{F}(x;\kappa) &=\bar\alpha_s^2\int_0^1 dy_1\,dy_2\,p_{qq}(y_1)\,p_{qq}(y_2)\,\bigl[\delta(x-y_1)-\delta(x-y_1y_2)\bigr]\nonumber\\
&\qquad\times\int_0^1\frac{d\theta_1^2}{\theta_1^2}\frac{d\theta_2^2}{\theta_2^2}\,\Theta(\theta_1^2>\theta_2^2)\,\Theta(\theta_1^2>\lambda^2)\,\Theta_{\rm strip}\nonumber\\
\label{eq:b2msbarzgen}
&=\bar\alpha_s^2\,L \int_0^1 dy_1\, dy_2 \,p_{qq}(y_1)\, p_{qq}(y_2) \,\ln y_1^{2\kappa} \left[
\delta(x-y_1y_2)
-\delta(x-y_1)
\right]\\
\label{eq:b2msbarzgen2}
&=\kappa\,\bar\alpha_s^2\,L\;\delta P^{(1)}(x).
\end{align}
For eq.~\eqref{eq:b2msbarzgen}, the $\theta_2$ integral over the strip gives its width, $-\ln y_1^{2\kappa}$. In the strip $\theta_2>\lambda$, so $\Theta(\theta_1^2>\lambda^2)$ is automatic and the $\theta_1$ integral gives $\ln(1/\theta_2^2)=L$, up to terms beyond NLL. For eq.~\eqref{eq:b2msbarzgen2}, the difference of delta functions acts as the plus prescription on $p_{qq}(y_2)$, giving $P^{(0)}_{qq}$, and $\ln y_1$ vanishes at $y_1=1$, so $p_{qq}(y_1)\ln y_1=P^{(0)}_{qq}(y_1)\ln y_1$. The result is $\kappa$ times $\delta P^{(1)}$ of eq.~\eqref{eq:deltaP1}. This single logarithm, which carries the $\kappa$ dependence, comes from $\theta_2\sim\lambda\ll\theta_1\ll1$, i.e.\ from the strongly angular-ordered regime.

\paragraph{The NLO kernel.} 
Through eqs.~\eqref{eq:factorisation} and~\eqref{eq:DGLAP}, a term $\bar\alpha_s^2L\,\delta P^{(1)}$ in the jet fragmentation function is a term $\delta P^{(1)}$ in the NLO kernel. Eq.~\eqref{eq:b2msbarzgen2} therefore adds $\kappa\,\delta P^{(1)}$ to the contributions that do not depend on $\kappa$, which give the $\kappa=0$ kernel of eq.~\eqref{eq:deltaP1}, so overall the kernel deviates from the $\overline{\text{MS}}$ one by
\begin{equation}
\label{eq:B2MSbargen}
\delta P^{(1)}_{\kappa} = (\kappa-1)\, \delta P^{(1)}.
\end{equation}
The coefficient $\kappa-1$ is minus the boost weight of the cut, eq.~\eqref{eq:cut-kt}, so the kernel is the $\overline{\text{MS}}$ one exactly when the cut is boost invariant, as Ref.~\cite{vanBeekveld:2024jnx} observed for the $k_t$ cut ($\kappa=1$). In the non-singlet channel $P^{(1),\mathrm{AP}}_{\rm NS}-\delta P^{(1)}$ is the space-like $\overline{\text{MS}}$ kernel~\cite{Curci:1980uw}, so the kernel interpolates linearly between the time-like kernel at $\kappa=1$ and the space-like one at $\kappa=0$. Finally we note that the argument of the coupling multiplying $\kappa\,\delta P^{(1)}$ is not fixed at this perturbative order; Sec.~\ref{sec:kernel-bc} fixes it.

\paragraph{Other channels.} The logarithm $\ln y_1^{2\kappa}$ in eq.~\eqref{eq:b2msbarzgen} comes only from the energy that the parent of the narrower splitting has after the wider one. The same logarithm therefore appears for any two successive $1\to2$ splittings strongly ordered in angle. We have shown only in the $C_F^2$ channel that the other contributions to the NLO kernel do not depend on $\kappa$, but we expect this in every channel. With the $\kappa=0$ kernels of Ref.~\cite{vanBeekveld:2024jnx}, the NLO kernels are then
\begin{equation}
P^{(1)}_{ik}=P^{(1),\mathrm{AP}}_{ik}+(\kappa-1)\,\delta P^{(1)}_{ik},\qquad
\delta P^{(1)}_{ik}=\sum_j\bigl(2\ln z\,P^{(0)}_{jk}\bigr)\otimes P^{(0)}_{ij},
\label{eq:Pik-general}
\end{equation}
where the $\ln z$ sits on the wider splitting, $k\to j$. The $\delta P^{(1)}_{ik}$ are given for all channels in Ref.~\cite{vanBeekveld:2024jnx}, and the $C_F^2$ part of $\delta P^{(1)}_{qq}$ is $\delta P^{(1)}$ of eq.~\eqref{eq:deltaP1}. Together with the coefficient functions and boundary terms of Sec.~\ref{sec:lo}, eq.~\eqref{eq:Pik-general} gives the NLL prediction at order $\alpha_s^2$ for the jet fragmentation function.

\subsection{Comparison to \textsc{Event2}}
\label{sec:event2}

To test the NLL prediction, with the NLO kernels of eq.~\eqref{eq:Pik-general}, at order $\alpha_s^2$ we use the numerical NLO code \textsc{Event2}~\cite{Catani:1996jh,Catani:1996vz}. We show results at $\kappa=\tfrac12$, away from both the small-$R$ ($\kappa=0$) and $k_t$ ($\kappa=1$) cases; comparisons at other intermediate values of $\kappa$ also support our result.
At this order the jet fragmentation function has terms in $L^2$, $L$ and $L^0$. Our NLL result does not fix the $L^0$ term, so we compare differences between two values of the cut, in which this term cancels. With $A_2(z,\lambda)$ the coefficient of $\bar\alpha_s^2(Q^2)$ in $\frac{1}{\sigma_0}\frac{d\sigma^{\rm jet}}{dz}$, we define
\begin{equation}
\label{eq:Delta2}
\Delta_2(z,\lambda_1,\lambda_2)=\bigl[A_2^{\textsc{Event2}}-A_2^{\rm pred}\bigr](z,\lambda_1)-\bigl[A_2^{\textsc{Event2}}-A_2^{\rm pred}\bigr](z,\lambda_2),
\end{equation}
which we plot in the normalisation of Ref.~\cite{vanBeekveld:2024jnx}. If our prediction is correct to NLL, $\Delta_2$ vanishes up to power corrections in $\lambda$.

\begin{figure}
    \centering
    \includegraphics[width=\textwidth]{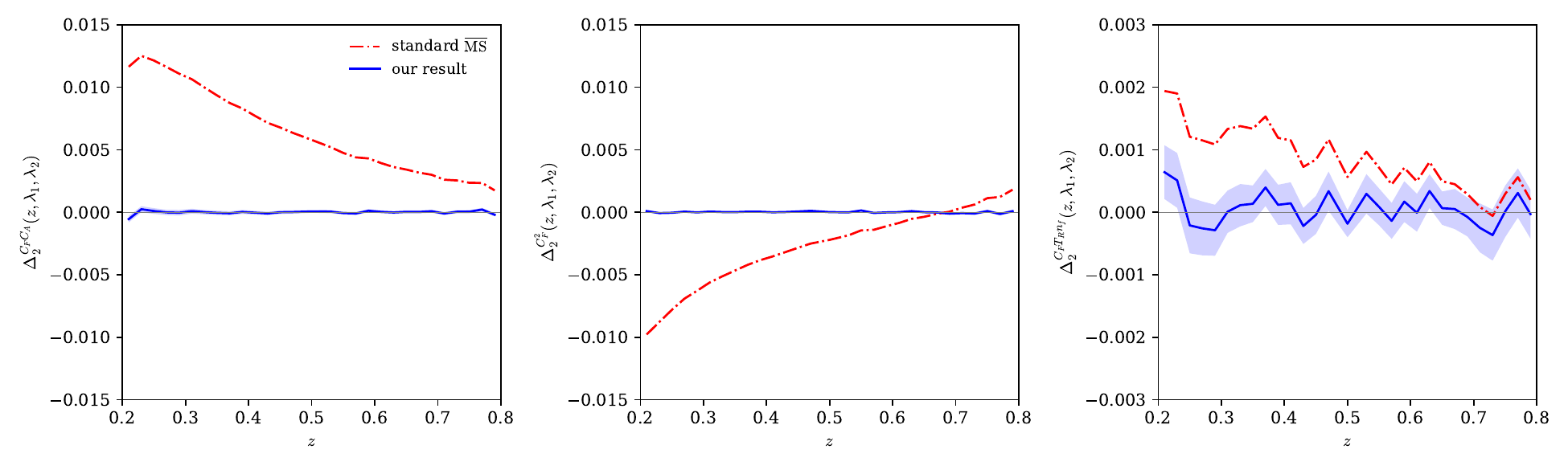}
    \caption{$\Delta_2(z,\lambda_1,\lambda_2)$ of eq.~\eqref{eq:Delta2} for $\kappa=\tfrac12$, $\lambda_1^2=10^{-5}$ and $\lambda_2^2=2.5\times10^{-6}$, in the $C_F C_A$ (left), $C_F^2$ (middle) and $C_F T_R n_f$ (right) colour channels. Red dot-dashed: standard NLO $\overline{\text{MS}}$ anomalous dimensions; blue solid: our result; band: statistical uncertainty of \textsc{Event2} ($10^{12}$ events). The two bins adjacent to $z=\tfrac12$ are combined (see text).}
    \label{fig:event2-checks}
\end{figure}

Fig.~\ref{fig:event2-checks} shows $\Delta_2$ in the three relevant colour channels. With our prediction (blue), $\Delta_2$ is consistent with zero. The red curve keeps the same boundary condition but uses the standard $\overline{\text{MS}}$ kernel, and is clearly not. The agreement in the $C_FC_A$ and $C_FT_Rn_f$ channels also tests the extension to the other channels, eq.~\eqref{eq:Pik-general}. The two bins adjacent to $z=\tfrac12$ are combined, since the equal-energy point of the cut induces a power correction there that largely cancels in the combined bin.

\section{All-orders results at NLL accuracy}
\label{sec:allorders-nsl}

The order $\alpha_s^2$ calculation of Sec.~\ref{sec:fixedorder} showed that the dependence on $\kappa$ comes only from the strongly-ordered region. There, the narrower emission is tested against the cut with the energy its parent has left after the wider emission. In this section we follow this mechanism to all orders and obtain the full jet fragmentation function to NLL accuracy, at fixed $z\in(0,1)$ with $0\le\kappa\le1$. We do this in two steps. First we compute the $\kappa$-dependent part, the ratio of the result at $\kappa$ to that at $\kappa=0$. Then we combine it with the $\kappa=0$ result, which is known to NLL accuracy~\cite{vanBeekveld:2024jnx}. We work in the non-singlet channel, but expect the result to extend to all channels by the same argument as at order $\alpha_s^2$. 

In Sec.~\ref{sec:chain} we write down the leading-logarithmic probability for the quark to emit any number of collinear gluons, strongly ordered in angle, together with the condition for each of them to be resolved, and show that, at NLL, $\kappa$ enters only through the cut on the narrowest resolved emission. In Sec.~\ref{sec:tower} we sum over the wider emissions to obtain the ratio to the $\kappa=0$ result. In Sec.~\ref{sec:combination} we multiply this ratio by the NLL result at $\kappa=0$ and write the product in the DGLAP form of eq.~\eqref{eq:DGLAP}, with a $\kappa$-dependent kernel and boundary condition.

\subsection{Collinear emissions and clustering}
\label{sec:chain}

We compute the non-singlet jet fragmentation function $D^{\rm jet}_{\rm NS}$ following the generating-functional approach, formulated for microjets at leading-logarithmic accuracy in Ref.~\cite{Dasgupta:2014yra}, extended to NLL in Ref.~\cite{vanBeekveld:2023lsa} and applied to the jet fragmentation function at that accuracy in Ref.~\cite{vanBeekveld:2024jnx}.
The evolution of the quark is a chain of primary gluon emissions, ordered in angle. Let $dP_n$ be the probability of a chain of $n$ such emissions, with given angles and energy fractions; it is obtained from the quark generating functional as in App.~C of Ref.~\cite{vanBeekveld:2024jnx}. Then
\begin{equation}
D^{\rm jet}_{\rm NS}(z,E,\mu_J;\kappa)=\sum_n\int dP_n\,\delta(z-x),
\label{eq:DNS}
\end{equation}
where $x$ is the energy fraction of the jet containing the quark, determined by the clustering algorithm. We work with Mellin moments, in which the convolution of eq.~\eqref{eq:DGLAP} becomes a product, and write
\begin{equation}
\mathcal{D}_N(\kappa)=\int_0^1dz\,z^{N-1}D^{\rm jet}_{\rm NS}(z,E,\mu_J;\kappa).
\end{equation}

We evaluate eq.~\eqref{eq:DNS} with the leading-logarithmic $dP_n$, which describes emissions strongly ordered in angle. At order $\alpha_s^2$ such emissions give all of the $\kappa$ dependence (Sec.~\ref{sec:nlo-considerations}), and in Sec.~\ref{sec:combination} we argue that they give all of it at NLL to all orders. We then obtain the full NLL result by combining with the $\kappa=0$ calculation of Ref.~\cite{vanBeekveld:2024jnx}.

As in Sec.~\ref{sec:cut}, energy fractions are with respect to $E=Q/2$. For convenience we switch to the angular variable \mbox{$u\equiv\ln(1/\theta^2)$}. At leading-logarithmic accuracy the emissions are independent. The quark emits gluons $i=1,\dots,n$, ordered in angle with the widest first, $0<u_1<\dots<u_n$, and keeps the fraction $y_i$ of its energy at emission $i$. Then
\begin{equation}
dP_n=\prod_{i=1}^n\bar\alpha_s(E^2e^{-u_i})\,du_i\,p_{qq}(y_i)\,dy_i\times\Delta_n.
\label{eq:dPn}
\end{equation}
Each factor $\bar\alpha_s(E^2\theta^2)\,(d\theta^2/\theta^2)\,p_{qq}(y)\,dy$ is the probability of one emission at angle $\theta$. Only the quark emits: in the non-singlet channel the branching of the gluons can be treated inclusively to NLL accuracy, as for $\kappa=0$~\cite{vanBeekveld:2024jnx}. $\Delta_n$ is the product of the Sudakov factors between successive emissions, which contain the virtual corrections and are fixed, as usual, by unitarity. With the Sudakov factors set to one, the $n=2$ term of eq.~\eqref{eq:dPn} is the strongly-ordered integrand of eq.~\eqref{eq:doublerealso}. If the emissions in a set $S\subseteq\{1,\dots,n\}$ are real, then before emission $i$ the quark carries the energy fraction
\begin{equation}
\zeta_i=\prod_{k\in S,\,k<i}y_k,
\end{equation}
and gluon $i$ carries $g_i=\zeta_i(1-y_i)$.

\paragraph{Clustering of strongly-ordered emissions.} With strong angular ordering, the pair closest in angle is always the quark jet and the narrowest  gluon not yet tested for clustering, and, as in Sec.~\ref{sec:nlo-considerations}, the angle of a gluon to the quark jet can be taken to be equal to its angle to the final quark. 
The clustering of Sec.~\ref{sec:cut} therefore tests the real gluons from the narrowest to the widest, and gluon $i$ is resolved when
\begin{equation}
u_i<L+2\kappa\ln\frac{\min(j_i,g_i)}{2},
\label{eq:rule}
\end{equation}
where $g_i$ is the energy fraction of gluon $i$ and $j_i$ that of the quark jet when gluon $i$ is tested, i.e.\ of the quark together with the unresolved gluons narrower than $i$. The factor $\frac12$ converts these fractions of $E$ into the fractions of $Q$ in eq.~\eqref{eq:cut-kappa}. For $\kappa=0$ the condition is $u_i<L$ for every gluon, and eq.~\eqref{eq:DNS} reduces to the Cambridge form $\delta(z-\prod_iz_i)\prod_i\Theta(\theta_i^2-R^2)$ of Ref.~\cite{vanBeekveld:2024jnx}.
For two emissions, $n=2$, eq.~\eqref{eq:rule} reproduces the conditions of eq.~\eqref{eq:Theta-oo-oi}. Gluon 2 is tested first, with $j_2=y_1y_2$ and $g_2=y_1(1-y_2)$, as in the second factor of $\Theta_{o,o}$. If it is unresolved, gluon 1 is tested against the jet made of the quark and gluon 2, with $j_1=y_1$, as in $\Theta_{o,i}$.

\paragraph{The leading-logarithmic chain.} We now write out $\mathcal{D}_N(\kappa)$ by combining eqs.~\eqref{eq:DNS}--\eqref{eq:dPn}. We expand each Sudakov factor in $\Delta_n$ in powers of $\bar\alpha_s$, which amounts to expanding the virtual corrections order by order. By unitarity, a virtual emission has the same weight as a real one, with a minus sign. What remains is a sum over $n$, the total number of emissions, each of which is either real or virtual. The real emissions form the set $S\subseteq\{1,\dots,n\}$, which determines the energy fraction $x(S)$ of the jet:
\begin{multline}
\mathcal{D}_N(\kappa)=\sum_{n\ge0}\int_{0<u_1<\dots<u_n<L}\prod_{i=1}^n\bar\alpha_s(E^2e^{-u_i})\,du_i\\
\times\int_0^1\prod_{i=1}^n dy_i\,p_{qq}(y_i)
\sum_{S\subseteq\{1,\dots,n\}}(-1)^{n-|S|}\,x^{N-1}(S),
\label{eq:chain}
\end{multline}
with $|S|$ the number of real emissions, so that $(-1)^{n-|S|}$ gives each of the $n-|S|$ virtual emissions its minus sign, and $x(S)$ the energy fraction of the quark together with the gluons in $S$ that eq.~\eqref{eq:rule} leaves unresolved, which to NLL accuracy is that of the quark jet. By eq.~\eqref{eq:rule}, for $\kappa\ge0$ a real emission at $u>L$ is unresolved and so cancels against its virtual counterpart, which gives the upper limit $L$.

\paragraph{Origin of the $\kappa$ dependence.}

By eq.~\eqref{eq:rule}, gluon $i$ is resolved below a ceiling, $u_i<L+c_i$, with shift $c_i=2\kappa\ln\frac{\min(j_i,g_i)}{2}$, which is of order one except at the integrable endpoint $y_i\to1$. The ordered angular volume for $n$ such emissions, each with its own shift, is
\begin{equation}
V=\int_{0<u_1<\dots<u_n}\prod_{i=1}^n du_i\,\Theta(L+c_i-u_i)
=\frac{L^n}{n!}+c_n\frac{L^{n-1}}{(n-1)!}+\mathcal{O}(L^{n-2}).
\label{eq:volume}
\end{equation}
Multiplied by $\bar\alpha_s^n$, the first term gives the leading logarithms, $\bar\alpha_s^nL^n$, the second the next-to-leading logarithms, $\bar\alpha_s^nL^{n-1}$, and the rest is beyond NLL. Thus only the shift $c_n$ of the smallest-angle emission enters at NLL.  For $n=2$, eq.~\eqref{eq:volume} is the statement used in Sec.~\ref{sec:fixedorder}, eq.~\eqref{eq:Delta-NLL}, that the energy factor in the condition on the larger-angle emission can be dropped.

\subsection{Resummation of the $\kappa$-dependent terms}
\label{sec:tower}

We now resum eq.~\eqref{eq:chain}. By eq.~\eqref{eq:volume}, to NLL accuracy the $u$ integral of every emission can be taken to end at $L$, except that of the narrowest, which ends at $L+c_n$. Our strategy is to evaluate eq.~\eqref{eq:chain} first without this shift, and then to add the change due to it, which carries the $\kappa$ dependence. We use one-loop running, $d\bar\alpha_s/d\ln\mu^2=-b_0\bar\alpha_s^2$ with $b_0=\frac{11}{6}C_A-\frac23T_Rn_f$, and the leading-logarithmic evolution time from $\mu_J$ to $E$,
\begin{equation}
\label{eq:t}
t=\int_{\mu_J^2}^{E^2}d\ln\mu^2\,\bar\alpha_s(\mu^2).
\end{equation}
For a distribution $f$ we write $f_N=\int_0^1dz\,z^{N-1}f(z)$, and we define
\begin{gather}
\gamma_N=\int_0^1\!dz\,(z^{N-1}-1)\,p_{qq}(z),\qquad
\gamma'_N=\int_0^1\!dz\,z^{N-1}\ln z\,p_{qq}(z),\nonumber\\
H_N=\int_0^1\!dz\,(z^{N-1}-1)\ln\frac{\min(z,1-z)}{2}\,p_{qq}(z),
\label{eq:mellin}
\end{gather}
with $\delta\gamma_N\equiv2\gamma_N\gamma'_N$. Here $\gamma_N$ is the moment of $P^{(0)}_{qq}$, and $\gamma'_N=\partial_N\gamma_N$.

Without the shift, every emission in eq.~\eqref{eq:chain} runs over $0<u<L$, so every real emission is resolved and \mbox{$x(S)=\zeta_{n+1}$}, the energy fraction of the quark after all $n$ emissions. Since $\zeta_{n+1}=\prod_{i\in S}y_i$, each emission enters the sum over $S$ independently: it contributes a factor $y_i^{N-1}$ if it is real and $-1$ if it is virtual. The sum therefore factorises into $\prod_i(y_i^{N-1}-1)$. Integrated against $p_{qq}(y_i)$, each factor gives $\gamma_N$ of eq.~\eqref{eq:mellin}. The angular integrand is a product of identical factors, each of which integrates to $t$ over $0<u<L$, so the chain exponentiates,
\begin{equation}
\mathcal{D}_N\big|_{c=0}=\sum_{n\ge0}\frac{(t\gamma_N)^n}{n!}=e^{t\gamma_N}.
\label{eq:LLchain}
\end{equation}

We now add the change due to the shift. It changes only the range of the narrowest emission, which now ends at $u_n=L+c_n$ rather than at $L$. As the narrowest emission, it is tested first, with $j_n=\zeta_ny_n$ and $g_n=\zeta_n(1-y_n)$ in eq.~\eqref{eq:rule}, so
\begin{equation}
c_n=2\kappa\ln\zeta_n+2\kappa\ln\frac{\min(y_n,1-y_n)}{2}.
\label{eq:ceiling}
\end{equation}
Since $c_n<0$, this removes from the $u_n$ integral the strip $L+c_n<u_n<L$. In this strip, if the emission is real, then $x=\zeta_ny_n$, and if it is virtual, $x=\zeta_n$. The wider emissions are as in eq.~\eqref{eq:chain}, with $n-1$ in place of $n$. The change is therefore
\begin{multline}
\delta\mathcal{D}_N=-\sum_{n\ge1}\int_{0<u_1<\dots<u_{n-1}<L}\prod_{i=1}^{n-1}\bar\alpha_s(E^2e^{-u_i})\,du_i\int_0^1\prod_{i=1}^{n-1}dy_i\,p_{qq}(y_i)\\
\times\sum_{S'\subseteq\{1,\dots,n-1\}}(-1)^{n-1-|S'|}\,\zeta_n^{N-1}\int_0^1dy_n\,p_{qq}(y_n)\,\bigl(y_n^{N-1}-1\bigr)\int_{L+c_n}^{L}\bar\alpha_s(E^2e^{-u_n})\,du_n.
\label{eq:shift}
\end{multline}

The strip has width $|c_n|=\mathcal{O}(1)$ at $u_n\simeq L$, where the coupling is $\bar\alpha_s(E^2e^{-L})=\bar\alpha_s(\mu_J^2)$. Its running across the strip is beyond NLL, so
\begin{equation}
\int_{L+c_n}^{L}\bar\alpha_s(E^2e^{-u_n})\,du_n=-c_n\,\bar\alpha_s(\mu_J^2).
\end{equation}
 The $y_n$ integral then carries the factor $c_n$ of eq.~\eqref{eq:ceiling}, and its two terms give
\begin{align}
\int_0^1dy_n\,p_{qq}(y_n)\,\bigl(y_n^{N-1}-1\bigr)\,2\kappa\ln\frac{\min(y_n,1-y_n)}{2}&=2\kappa H_N,\label{eq:yn-H}\\
\int_0^1dy_n\,p_{qq}(y_n)\,\bigl(y_n^{N-1}-1\bigr)\,2\kappa\ln\zeta_n&=2\kappa\,\gamma_N\ln\zeta_n .\label{eq:yn-zeta}
\end{align}
Both terms multiply $\zeta_n^{N-1}$ inside the integrals over the $n-1$ wider emissions in eq.~\eqref{eq:shift}. The term of eq.~\eqref{eq:yn-H} does not depend on the wider emissions, so it factors out of these integrals. What remains is the unshifted chain of eq.~\eqref{eq:chain} with $n-1$ emissions, and the sum over $n$ gives $e^{t\gamma_N}$, as in eq.~\eqref{eq:LLchain}. The term of eq.~\eqref{eq:yn-zeta} instead depends on the energy fractions of the wider real emissions through $\ln\zeta_n$, so it has to be integrated with them. We write $\zeta_n^{N-1}\ln\zeta_n=\partial_N\zeta_n^{N-1}$, where $\partial_N$ is the derivative with respect to $N$. Nothing else in the integrals over the wider emissions depends on $N$, so $\partial_N$ can be taken outside them. They then give $\partial_Ne^{t\gamma_N}=t\gamma'_Ne^{t\gamma_N}$. Altogether, with $\delta\gamma_N=2\gamma_N\gamma'_N$,
\begin{equation}
\delta\mathcal{D}_N=\bar\alpha_s(\mu_J^2)\,e^{t\gamma_N}\big(2\kappa H_N+2\kappa\,t\,\gamma_N\gamma'_N\big)=\bar\alpha_s(\mu_J^2)\,e^{t\gamma_N}\big(2\kappa H_N+\kappa\,t\,\delta\gamma_N\big).
\end{equation}
Adding this to eq.~\eqref{eq:LLchain} gives eq.~\eqref{eq:chain} to NLL accuracy,
\begin{equation}
\mathcal{D}_N(\kappa)=e^{t\gamma_N}\Big[1+\bar\alpha_s(\mu_J^2)\big(\kappa\,t\,\delta\gamma_N+2\kappa\,H_N\big)\Big]+\mathcal{O}(\bar\alpha_s^nL^{n-2}).
\label{eq:tower}
\end{equation}
 
\subsection{The full result in DGLAP form}
\label{sec:combination}
\label{sec:kernel-bc}

Eq.~\eqref{eq:tower} is the leading-logarithmic ensemble of eq.~\eqref{eq:dPn}, evaluated to NLL accuracy. For this ensemble $e^{t\gamma_N}$ is $\mathcal{D}_N(0)$, and all of the $\kappa$ dependence sits in the bracket. At NLL the full result also needs what eq.~\eqref{eq:dPn} leaves out: the rest of the two-loop kernel, the two-loop running of the coupling and the remaining constants of order $\bar\alpha_s$. These do not depend on $\kappa$, so they enter only the prefactor, which becomes the NLL $\kappa=0$ result of Ref.~\cite{vanBeekveld:2024jnx}. Like the $\kappa$-dependent terms, each of them is one logarithm down on the leading-logarithmic evolution, so their interplay with the $\kappa$ dependence is beyond NLL and the bracket is unchanged:
\begin{equation}
\mathcal{D}_N(\kappa)=\mathcal{D}_N(0)\Big[1+\bar\alpha_s(\mu_J^2)\big(\kappa\,t\,\delta\gamma_N+2\kappa\,H_N\big)\Big].
\label{eq:nll-result}
\end{equation}

We want to write eq.~\eqref{eq:nll-result} as the DGLAP evolution of eq.~\eqref{eq:DGLAP} from $\mu_J$ to $E$. In moment space its solution is
\begin{equation}
\mathcal{D}_N=\big[1+\bar\alpha_s(\mu_J^2)\,B_N\big]\exp\Big(\int_{\mu_J^2}^{E^2}d\ln\mu^2\,(P_{\rm NS})_N(\mu,\mu_J)\Big).
\label{eq:DGLAPsol}
\end{equation}
The kernel is what accumulates in the exponent. The boundary condition is the $\mu$-independent prefactor, where $B_N$ is the moment of the order-$\bar\alpha_s$ part of $D^{\rm jet}_{\rm NS}(z,\mu_J,\mu_J)$. Our task is to bring eq.~\eqref{eq:nll-result} into the form of eq.~\eqref{eq:DGLAPsol} and read off the kernel and the boundary condition.

The NLL $\kappa=0$ result of Ref.~\cite{vanBeekveld:2024jnx} already has this form, with kernel $P_{\rm NS}|_{\kappa=0}$ and boundary term $B_{\rm NS}(z;0)$, with moments $B_N(0)$. For the bracket of eq.~\eqref{eq:nll-result}, since $t$ is the integral of eq.~\eqref{eq:t}, the first term exponentiates,
\begin{equation}
1+\bar\alpha_s(\mu_J^2)\,\kappa\,t\,\delta\gamma_N=\exp\Big(\int_{\mu_J^2}^{E^2}d\ln\mu^2\,\kappa\,\bar\alpha_s(\mu^2)\,\bar\alpha_s(\mu_J^2)\,\delta\gamma_N\Big)+\mathcal{O}(\bar\alpha_s^nL^{n-2}).
\label{eq:expo}
\end{equation}
 The second term, $2\kappa H_N$, does not depend on $\mu$.  Eq.~\eqref{eq:nll-result} therefore reads, to NLL accuracy,
\begin{multline}
\mathcal{D}_N(\kappa)=\big[1+\bar\alpha_s(\mu_J^2)\big(B_N(0)+2\kappa H_N\big)\big]\\
\times\exp\Big(\int_{\mu_J^2}^{E^2}d\ln\mu^2\,\Big[(P_{\rm NS})_N\big|_{\kappa=0}+\kappa\,\bar\alpha_s(\mu^2)\,\bar\alpha_s(\mu_J^2)\,\delta\gamma_N\Big]\Big).
\label{eq:nll-dglap}
\end{multline}
Comparing with eq.~\eqref{eq:DGLAPsol}, and writing the $\kappa=0$ kernel of Ref.~\cite{vanBeekveld:2024jnx} explicitly in $z$ space, gives the kernel
\begin{equation}
\begin{aligned}
P_{\rm NS}(z,\mu,\mu_J)&=P^{\rm AP}_{\rm NS}(z,\mu)-(1-\kappa)\,\bar\alpha_s(\mu^2)\,\bar\alpha_s(\mu_J^2)\,\delta P^{(1)}(z),\\
P^{\rm AP}_{\rm NS}(z,\mu)&=\bar\alpha_s(\mu^2)\,P^{(0)}_{qq}(z)+\bar\alpha_s^2(\mu^2)\,P^{(1),{\rm AP}}_{\rm NS}(z),
\end{aligned}
\label{eq:kernel-NS}
\end{equation}
where $P^{\rm AP}_{\rm NS}$ is the standard time-like $\overline{\text{MS}}$ (Altarelli--Parisi) non-singlet kernel, $P^{(1),{\rm AP}}_{\rm NS}$ its two-loop part, and $\delta P^{(1)}$ is the kernel shift of eq.~\eqref{eq:deltaP1}, with moments $\delta\gamma_N$. The boundary condition, at coupling $\bar\alpha_s(\mu_J^2)$, is
\begin{equation}
B_{\rm NS}(z;\kappa)=B_{\rm NS}(z;0)+2\kappa\Big[\ln\frac{\min(z,1-z)}{2}\,p_{qq}(z)\Big]_+ ,
\label{eq:bc-NS}
\end{equation}
whose second term has moments $2\kappa H_N$, and whose first is the non-singlet part of eq.~\eqref{eq:DqBC-general} at $\kappa=0$,
\begin{equation}
B_{\rm NS}(z;0)=-2\Big[p_{qq}(z)\ln\bigl(z(1-z)\bigr)\Big]_+-C_F(1-z)+\frac{C_F}{2}\,\delta(1-z).
\label{eq:bc-NS0}
\end{equation} 

Expanded to order $\alpha_s^2$, eqs.~\eqref{eq:kernel-NS} and~\eqref{eq:bc-NS} agree with the results of Sec.~\ref{sec:fixedorder}.

What the results of Sec.~\ref{sec:fixedorder} do not fix is the coupling at which $\delta P^{(1)}$ acts. The product $\bar\alpha_s(\mu^2)\bar\alpha_s(\mu_J^2)$ differs from $\bar\alpha_s^2(\mu^2)$ first at order $\bar\alpha_s^3\ln(\mu^2/\mu_J^2)$, which gives $\bar\alpha_s^3L^2$ after the integral over $\mu$.
A term $\bar\alpha_s^3L^2$ is still NLL, so the choice of coupling matters at the accuracy we claim. For the $\kappa$-dependent part it is fixed by eq.~\eqref{eq:tower}, and for $\kappa=0$ by Ref.~\cite{vanBeekveld:2024jnx}.\footnote{The kernel in eq.~\eqref{eq:kernel-NS} depends on $\mu_J$, through the product $\bar\alpha_s(\mu^2)\bar\alpha_s(\mu_J^2)$, because we evolve in $\mu$. If instead the evolution equation is written in $\mu_J$, this dependence is equivalent to a factor of $z^{1-\kappa}$ in the scale of the coupling, which reduces to the factor $z$ noted in App.~C of Ref.~\cite{vanBeekveld:2024jnx} for $\kappa=0$.}

\section{Equivalent forms of the result}
\label{sec:forms}

As well as eq.~\eqref{eq:nll-dglap}, there are other physically appealing forms in which the jet fragmentation function can be written, of which we discuss two. In both, the kernel is the standard time-like $\overline{\text{MS}}$ one, and the cut enters only through the jet scale and the boundary condition. One could argue that this is natural, since the splitting functions are ultraviolet, while the cut modifies only the infrared measurement on the jet~\cite{Lee:2024icn}. Together, the two forms make our result simple to evaluate and connect it to others in the literature.

The forms differ in terms beyond NLL, which our calculation does not determine. To show that they agree at NLL, we first remove these subleading terms from eq.~\eqref{eq:nll-dglap}. What remains we call the pure NLL result, and each form reproduces it. The pure NLL result is also a target for a parton shower that is NLL accurate for collinear fragmentation~\cite{vanBeekveld:2024qxs}, which we test by clustering the final state of the shower with the procedure of Sec.~\ref{sec:cut}. At fixed $\alpha_sL$, the ratio of the resulting distribution to the NLL prediction must differ from one only at order $\alpha_s^2$, and we use this to validate our results.

\paragraph{The pure NLL result.} Take two-loop running, \mbox{$d\bar\alpha_s/d\ln\mu^2=-b_0\bar\alpha_s^2-b_1\bar\alpha_s^3$}, and let $\ell\equiv b_0\bar\alpha_s(E^2)L$. Expanding eq.~\eqref{eq:nll-dglap} in $\bar\alpha_s(E^2)$ at fixed $\ell$ and keeping the first two orders gives the pure NLL result,
\begin{equation}
\mathcal{D}^{\rm NLL}_N=(1-\ell)^{-\gamma_N/b_0}\Big[1+\frac{\bar\alpha_s(E^2)}{1-\ell}\Big(B_N+\frac{\gamma^{(1)}_N}{b_0}\,\ell+(1-\kappa)\frac{\delta\gamma_N}{b_0}\ln(1-\ell)-\frac{b_1\gamma_N}{b_0^2}\big(\ell+\ln(1-\ell)\big)\Big)\Big],
\label{eq:nsl-pure}
\end{equation}
where $B_N$ is the moment of $B_{\rm NS}(z;\kappa)$, eq.~\eqref{eq:bc-NS}, and $\gamma^{(1)}_N$ that of $P^{(1),{\rm AP}}_{\rm NS}$.

\paragraph{Shifted jet scale.} We first consider a form in which the jet fragmentation function follows standard $\overline{\text{MS}}$ evolution down to a modified jet scale. Let $\tilde D(z,\mu,\mu_0)$ solve eq.~\eqref{eq:DGLAP} with the standard $\overline{\text{MS}}$ kernel. Its boundary condition is $\tilde D(z,\mu_0,\mu_0)=\delta(1-z)+\bar\alpha_s(\mu_0^2)\,\tilde B(z)$. Then, to NLL accuracy,
\begin{equation}
D^{\rm jet}_{\rm NS}(z,E,\mu_J;\kappa)=\tilde D\big(z,E,\mu_J\,z^{1-\kappa}\big),\qquad
\tilde B(z)=B_{\rm NS}(z;\kappa)+2(1-\kappa)\ln z\;p_{qq}(z).
\label{eq:form-shift}
\end{equation}
The evolution starts from $\mu_J z^{1-\kappa}$, with $z$ the energy fraction of the observed jet. Expanded at fixed $\ell$, it reproduces eq.~\eqref{eq:nsl-pure}.

Numerically, this form needs only standard $\overline{\text{MS}}$ evolution: for each $z$, one evolves from $\mu_J z^{1-\kappa}$ with the boundary term $\tilde B$ and reads the result at that $z$.
It also connects to Ref.~\cite{vanBeekveld:2024jnx}: for $\kappa=0$ it is the prescription of Sec.~3.1.1 there, which starts $\overline{\text{MS}}$ evolution from $z\mu_J$, and for $\kappa=1$ it is the standard evolution found there for the $k_t$ cut.

The scale has a simple origin. For a cut on transverse momentum, $\kappa=1$, every emission is resolved above the same scale $\mu_J$, and the $\delta P^{(1)}$ term in eq.~\eqref{eq:kernel-NS} vanishes: the evolution is standard $\overline{\text{MS}}$ evolution through NLL, as Ref.~\cite{vanBeekveld:2024jnx} also found for this cut. For general $\kappa$, eq.~\eqref{eq:cut-kappa} can then be read as a cut on transverse momentum whose scale depends on the energy of the emitter.
A splitting off a parent of energy fraction $\zeta$, with transverse momentum $k_t$ relative to the parent's direction, is resolved when $k_t\gtrsim\mu_J\,\zeta^{1-\kappa}$, by eq.~\eqref{eq:cut-kt}. As we have seen in eq.~\eqref{eq:volume}, at NLL we need this effective cut only for the narrowest emission. Its parent's energy fraction is $\zeta_n\approx z$, so relative to the cut at $\kappa=1$ the scale moves to $\mu_J z^{1-\kappa}$.

\paragraph{Modified convolution.} One could choose to extend the shifted jet scale to every splitting, so that the daughter of each splitting comes with its own jet scale. A splitting with fraction $y$ leaves a daughter of energy $yE$, whose jet scale is $\mu_J y^{1-\kappa}$. With the standard $\overline{\text{MS}}$ kernel and the boundary condition of eq.~\eqref{eq:bc-NS}, this gives an evolution with a modified convolution,
\begin{equation}
\frac{d}{d\ln\mu^2}D^{\rm jet}_{\rm NS}(z,\mu,\mu_J)=\int_z^1\frac{dy}{y}\,P^{\rm AP}_{\rm NS}(y,\mu)\,D^{\rm jet}_{\rm NS}\Big(\frac zy,\mu,\mu_J\,y^{1-\kappa}\Big).
\label{eq:form-box}
\end{equation}
Expanded at fixed $\ell$, this reproduces eq.~\eqref{eq:nsl-pure}.

The main appeal of this form is that it connects our result to the literature. In the soft-collinear effective theory (SCET) approach of Refs.~\cite{Lee:2024icn,Lee:2024tzc}, eq.~\eqref{eq:form-box} at $\kappa=0$ is, at NLL, the evolution of the jet function, written in Ref.~\cite{Lee:2024icn} with a modified convolution $\boxtimes$. There the hard function enters the cross section through the same modified convolution. We note that in eq.~\eqref{eq:factorisation} the ordinary convolution suffices at NLL, because $C^{\rm jet}_i$ is needed only to order $\alpha_s$. 
A similar modification of the convolution was proposed in Ref.~\cite{Dokshitzer:2005bf}, in the context of relating space-like and time-like evolution.

\paragraph{Comparing the forms.} Expanding eqs.~\eqref{eq:nll-dglap}, \eqref{eq:form-shift} and~\eqref{eq:form-box} in $\bar\alpha_s(E^2)$ at fixed $\ell$, one can confirm order by order that each agrees with eq.~\eqref{eq:nsl-pure} in every term of order $\bar\alpha_s^nL^n$ and $\bar\alpha_s^nL^{n-1}$, so that the forms differ from it, and from each other, only beyond NLL. We have verified this to all orders in Mellin space, for any $\kappa$ and with two-loop running: the NLL part of each form can be written in closed form as a function of $\ell$, and all three coincide with eq.~\eqref{eq:nsl-pure}.

\paragraph{Comparison with a toy parton shower.} To test our result independently, we compare it at $\kappa=1/2$ with the NLL collinear shower of Ref.~\cite{vanBeekveld:2024qxs}, following the small-$R$ test in Sec.~5.2 of that reference. There, a quark of energy $E$ is showered with emissions at angles above $R_0$ vetoed, the final state is clustered with a radius $R\ll R_0$, and the energy fraction $z$ of the jet containing the quark is measured. We replace both angular boundaries by our cut variable $v$ (with energies normalised to $E$ instead of $Q$). That is, we veto splittings with $v>\lambda_0$, and cluster the final state with the procedure of Sec.~\ref{sec:cut} and a cut $\lambda\ll\lambda_0\ll1$. We call the resulting distribution $X(z)$.

The NLL prediction is constructed in the same way as eq.~(5.6) of Ref.~\cite{vanBeekveld:2024qxs}. In moment space,
\begin{equation}
\mathcal{D}^{\rm NLL}_N(\lambda,\lambda_0)=\frac{1+\bar\alpha_s(E^2\lambda^2)\,B_N}{1+\bar\alpha_s(E^2\lambda_0^2)\,B_N}\,\exp\Big(\int_{E^2\lambda^2}^{E^2\lambda_0^2}d\ln\mu^2\,(P_{\rm NS})_N(\mu,E\lambda)\Big),
\label{eq:shower-nll}
\end{equation}
where $D^{\rm NLL}(z)$ is its inverse Mellin transform, the kernel is that derived in Sec.~\ref{sec:kernel-bc}, eq.~\eqref{eq:kernel-NS}, and $B_N$ is the moment of the boundary condition $B_{\rm NS}(z;\kappa)$ of eq.~\eqref{eq:bc-NS}, both at $\kappa=1/2$. The boundary conditions match this kernel to the observable. At the jet scale $E\lambda$ this is the numerator, as in eq.~\eqref{eq:DGLAPsol}. Here the observable is also defined by a cut at the hard scale $E\lambda_0$, so the same matching is needed there, and gives the denominator.\footnote{Equivalently, at NLL one can drop both factors and replace $P^{(1),{\rm AP}}_{\rm NS}$ by $P^{(1),{\rm AP}}_{\rm NS}+b_0B_{\rm NS}$ in the kernel. The NLO kernels change in the same way when the factorisation scheme of parton distribution functions is changed~\cite{Delorme:2026vln}.} Here $\min(z,1-z)/2$ in $B_{\rm NS}$ becomes $\min(z,1-z)$, because the energies are normalised to $E$. Keeping only the NLL terms, eq.~\eqref{eq:shower-nll} is eq.~\eqref{eq:nsl-pure} with $\bar\alpha_s(E^2)\to\bar\alpha_s(E^2\lambda_0^2)$, $L=\ln(\lambda_0^2/\lambda^2)$ and $B_N\to\ell\,B_N$.

\begin{figure}[t]
\centering
\includegraphics[width=\textwidth]{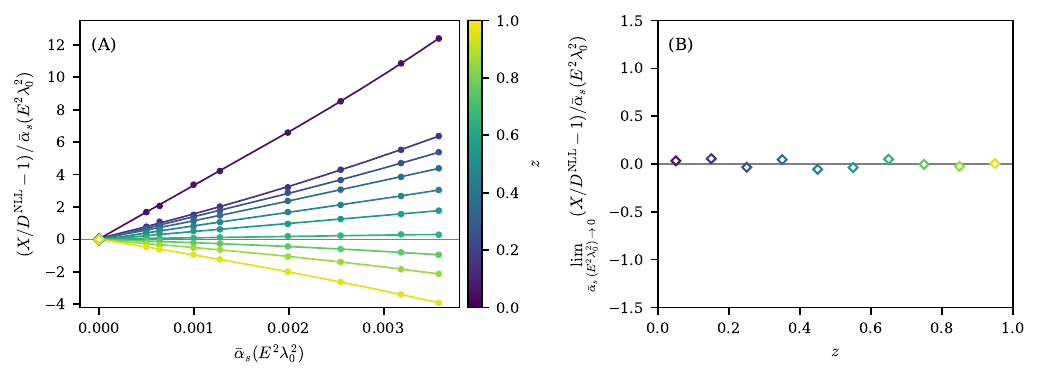}
\caption{The NLL shower relative to the NLL prediction, eq.~\eqref{eq:shower-nll}, for $\kappa=1/2$ at fixed $\ell=0.488$. The shower is run at eight values of $\alpha_s(E^2\lambda_0^2)$ from $0.003125$ to $0.0225$, with a cut-off $z_c=10^{-6}$ on the energy fraction of each emission. (A)~$(X/D^{\rm NLL}-1)/\bar\alpha_s(E^2\lambda_0^2)$ against $\bar\alpha_s(E^2\lambda_0^2)$, one line per bin of $z$. Lines are cubic fits, extrapolated to $\bar\alpha_s\to0$ (open diamonds). (B)~The extrapolated values against $z$; their statistical uncertainties are between $0.013$ and $0.045$. A result that is NLL accurate extrapolates to zero.}
\label{fig:forms}
\end{figure}

At fixed $\ell$, a result that is NLL accurate differs from $D^{\rm NLL}$ by terms of relative order $\bar\alpha_s^2$, so $(X/D^{\rm NLL}-1)/\bar\alpha_s$ vanishes as $\bar\alpha_s\to0$, where $\bar\alpha_s$ is evaluated at $E^2\lambda_0^2$. An error at NLL would instead leave a limit of order one. We keep $\ell$ fixed by choosing $\lambda$ at each value of $\alpha_s$ so that $\alpha_s\ln(\lambda_0/\lambda)=0.4$, as in Ref.~\cite{vanBeekveld:2024qxs}. In our notation this is $\ell=0.4\,b_0/\pi=0.488$, with $n_f=5$ and, also as in Ref.~\cite{vanBeekveld:2024qxs}, $C_F=C_A/2=3/2$. In each bin of $z$ we then fit $(X/D^{\rm NLL}-1)/\bar\alpha_s$ with a polynomial in $\bar\alpha_s$ and extrapolate it to zero. Fig.~\ref{fig:forms} shows good agreement.

\section{Conclusions}
In this article we have studied the NLL evolution of fragmentation functions (FFs) defined with a generalised collinear cut-off. Our studies have been motivated by previous work~\cite{vanBeekveld:2024jnx,vanBeekveld:2024qxs}
which examines the evolution of similar FFs for specific cases, namely small-$R$ jets~\cite{vanBeekveld:2024jnx}, and Cambridge jets defined with a transverse momentum cut-off.
The main results of previous work were to establish that at NLL accuracy the transverse momentum cut-off case coincided with the standard DGLAP evolution of $\overline{\text{MS}}$ FFs.   On the other hand, the small-$R$ case could be expressed via a modified kernel relative to NLO DGLAP, or alternatively written as a modified convolution structure involving an energy-fraction dependent modification of the jet scale~\cite{Lee:2024tzc,Lee:2024icn}. A notable feature of the small-$R$ result was that the shift in the kernel at NLO was given by a function $\delta P_{ik}^{(1)}(z)$ that also enters the difference between NLO kernels for time-like and space-like collinear evolution. 

In this work we pursued the question of FF evolution for a general kinematic cut-off. To connect with previous work we took the case of Cambridge jets but used a new resolution cut-off on a kinematic variable $v(\alpha,\beta)$ with the exponents $\alpha$ and $\beta$ being inspired by generalised angularities. The case $\alpha=0$ gives an angular cut as for small-$R$ jets while $\alpha=1, \beta=0$ gives the previously studied transverse momentum cut. 

We carried out analytical studies in the NLO non-singlet channel using triple-collinear splitting functions and the
one-loop virtual corrections to a collinear splitting. This allowed us to demonstrate that the general case can always be expressed in terms of a shifted kernel, relative to NLO DGLAP. The general shift turns out to be simply proportional to $(\kappa-1)\delta P_{ik}^{(1)}(z)$ with $\kappa=\frac{\alpha}{1+\beta}$, and is hence consistent with the known results for $\kappa=0$ (angular cut) and $\kappa=1$ (transverse momentum cut). We highlighted the origin of the shift as a kinematic effect in the strongly angular-ordered region, separating this part of the calculation from the other universal elements. We also checked that our result holds as expected in all three colour channels using the NLO numerical code \textsc{Event2}.

Following this, we derived an NLL resummed result by again focussing on the non-singlet channel for simplicity, which we expect to extend to the full inclusive spectrum. We demonstrated that our result can be written in multiple equivalent forms and highlighted the connections thereof to the existing literature. We also tested our all-orders result against an NLL toy parton shower in the non-singlet channel. Here we found that our results agreed with the shower in the limit $\alpha_s \to 0$ at fixed values of $\alpha_s L$, which serves to eliminate spurious NNLL terms in the shower.

We envisage a number of opportunities for extensions of and further studies related to this work. One important area of applicability is for tests of future NNLL parton shower algorithms which will capture the NLL accuracy for fragmentation observables that we have obtained here.  While NNLL accurate showers already exist for wide classes of observables~\cite{FerrarioRavasio:2023,vanBeekveld:2024NNLL}, the extension to fragmentation functions and related observables is still awaited. A proof of concept was developed in terms of the toy shower algorithm of Ref.~\cite{vanBeekveld:2024qxs} (see also Refs.~\cite{Jadach:2011jw,Hartgring:2013jma,Jadach:2013iaa,Jadach:2016zqv,Li:2016yez,Hoeche:2017hno,Hoeche:2017iem,Dulat:2018vuy} for related shower studies), to which we have compared the results of this paper in the non-singlet channel. One can imagine carrying out similar studies with full shower algorithms as a means of testing their logarithmic accuracy beyond the transverse momentum and angular cut special cases. 

It would also be of interest to extend our calculations to NNLL accuracy, where for the small-$R$ case results are already known~\cite{Generet:2025vth}. It remains to be seen, however, if the simple shift, or equivalent modifications to NLO DGLAP that relate the observables across our family at NLL, can be generalised to NNLL. At this level, among other effects, one will also need to consider the role of recombination effects that we were able to neglect here, which greatly facilitated the derivation of our current results.

Finally, in terms of phenomenology, one can experimentally probe the evolution of the fragmentation functions we have introduced. Here we have studied the case of jets in $e^+e^-$ annihilation, but we expect the collinear evolution we have derived to be process independent. This suggests that, by selecting high-transverse-momentum LHC jets defined with the anti-$k_t$ algorithm \cite{Cacciari:2008gp} and re-clustering their constituents using our resolution parameters, our results can serve as a basis to obtain the resulting microjet spectrum to NLL accuracy. We leave detailed investigations along these lines to future work.

\acknowledgments

The authors thank Melissa van Beekveld, Basem El-Menoufi, Jack Helliwell, Pier Monni, and Gavin Salam for useful discussions. AF also thanks them for providing him with the triple-collinear toy shower code of Ref.~\cite{vanBeekveld:2024qxs} for testing the results derived here. MD acknowledges the support of STFC via grants ST/X00077X/1 and ST/C004233/1. AF acknowledges the support of STFC via a PhD studentship.

\appendix
\section{NLO anomalous dimension details}
\label{app:nlo-details}
Here we perform a detailed calculation of the full anomalous dimension including the universal aspects. Throughout, $d\sigma$ stands for the $d\sigma^{q,\text{jet},\text{n-s},C_F^2}$ of eq.~\eqref{eq:nlo}.

In eq.~\eqref{eq:nlo} the energy fractions are $z_i=E_i/E$, with $z_1=1-y_1$, $z_2=y_1(1-y_2)$, $z_3=y_1y_2$, and $\theta_i\equiv\theta_{i3}$ is the angle between gluon $i$ and the final quark (Fig.~\ref{fig:kinematics}). The triple-collinear term is finite once at least one emission is outside the jet, as $x\neq1$ requires. In the $d$-dimensional remainder the real-emission difference has a $1/\epsilon$ pole, which cancels against $\mathcal{V}_1$, leaving finite NLL terms.
These two terms do not depend on the cut variable at NLL accuracy, and for an angular cut they give the NLO kernel of eq.~\eqref{eq:deltaP1}.

We need the full triple-collinear splitting function and phase space. In particular in the notation of eq.~\eqref{eq:nlo} we have that 
\begin{equation}
P_{1\to3} = \frac{1}{2!} \frac{(8\pi\alpha_s\mu^{2\epsilon})^2}{s_{123}^2}
\langle \hat{P}\rangle,
\end{equation}
where the $\langle \hat{P}\rangle$ functions are given separated by colour factor in Refs.~\cite{Catani:1999ss,Campbell:1997hg}, and where we need only the $C_F^2$ pieces for our analysis.

We first focus on the double-gluon emission abelian contribution, $C_F^2 \langle \hat{P}^{\text{(ab)}}\rangle$. In the strongly-ordered limit $\theta_{23}\ll\theta_{13}$, and without the $1/2!$, $P_{1\to3}$ reduces to 
\begin{equation}
\label{eq:so}
P_{1\to3}^{\text{s-o}} = \frac{(8\pi\alpha_s\mu^{2\epsilon})^2}{E^4\,\theta_{13}^2\,\theta_{23}^2}\,\frac{p_{qq}(y_1,\epsilon)\,p_{qq}(y_2,\epsilon)}{y_1^3 (1-y_1)\, y_2(1-y_2)},
\end{equation}
i.e.\ proportional to a product of $1 \to 2$ splitting functions in the variables $y_1$ and $y_2$, with $p_{qq}(z,\epsilon)=C_F\left(\frac{1+z^2}{1-z}-\epsilon(1-z)\right)$.
 
We also need the phase-space factors where 
\begin{equation}
d\Phi_3 \equiv  \frac{y_1}{\pi} \frac{E^{4-4\epsilon}}{(4\pi)^{4-2 \epsilon}\Gamma(1-2\epsilon)}d\theta_{13}^2 d\theta_{23}^2 d\theta_{12}^2 \Delta^{-\frac{1}{2}-\epsilon} \Theta(\Delta)  (y_1^2 (1-y_1) y_2(1-y_2))^{1-2\epsilon} dy_1 dy_2,
\end{equation}
with the Gram determinant 
$\Delta = 4\theta_{ik}^2\theta_{jk}^2
- \left(\theta_{ij}^2 - \theta_{ik}^2 - \theta_{jk}^2\right)^2,
\qquad i \neq j \neq k$,
and 
\begin{equation}
d\Phi_2^2 \equiv
\frac{E^{4-4\epsilon}}
{(4\pi)^{4-2\epsilon}\Gamma(1-\epsilon)^2}
\,d\theta_{13}^2\,d\theta_{23}^2\,dy_1\,dy_2\,
\theta_{13}^{-2\epsilon}\theta_{23}^{-2\epsilon}
\left(y_1(1-y_1)\right)^{-2\epsilon}
\left(y_2(1-y_2)\right)^{-2\epsilon},
\end{equation}
\begin{equation}
P_{1 \to 2}^2 =\frac{(8\pi\,\alpha_s\mu^{2\epsilon})^2}{E^4}
\frac{p_{qq}(y_1,\epsilon)}{\theta_{13}^2}
\frac{p_{qq}(y_2,\epsilon)}{\theta_{23}^2}.
\end{equation}

 We can then write 
 \begin{multline}
 \label{eq:it1to2}
\int d\Phi_2^2 P_{1\to 2}^2 = \left(\frac{\alpha_s}{2\pi}\right)^2 \left( \frac{\mu^2}{E^2} \right)^{2\epsilon} \left(1-\frac{\pi^2}{6}\epsilon^2 \right) \\\int dy_1\,dy_2\,( y_2(1-y_2) y_1(1-y_1))^{-2\epsilon} p_{qq}(y_1,\epsilon) p_{qq}(y_2,\epsilon) \frac{d\theta_{13}^2}{\theta_{13}^{2(1+\epsilon)}} \frac{d\theta_{23}^2}{\theta_{23}^{2(1+\epsilon)}},
 \end{multline}
where $\alpha_s \equiv \alpha_s(\mu^2)$ and where the $1-\frac{\pi^2}{6}\epsilon^2$ factor arises from expanding $\frac{e^{2\epsilon \gamma_E}}{\Gamma(1-\epsilon)^2}$ to order $\epsilon^2$, sufficient for our purposes.

Moreover we note that the triple-collinear splitting function's strongly-ordered limit, eq.~\eqref{eq:so}, does not depend on $\theta_{12}$ in this channel. Hence we can freely perform the integral over $\theta_{12}$ (effectively a free azimuthal integral in this case) to write 
\begin{multline}
\label{eq:1to3so}
\int d\Phi_3 P^{\text{s-o}}_{1\to 3} = \left(\frac{\alpha_s}{2\pi}\right)^2 \left( \frac{\mu^2}{E^2} \right)^{2\epsilon} \left(1-\frac{\pi^2}{6}\epsilon^2 \right) \\\int dy_1\,dy_2\,(y_1^2 y_2(1-y_2) (1-y_1))^{-2\epsilon} p_{qq}(y_1,\epsilon) p_{qq}(y_2,\epsilon) \frac{d\theta_{13}^2}{\theta_{13}^{2(1+\epsilon)}} \frac{d\theta_{23}^2}{\theta_{23}^{2(1+\epsilon)}}.
\end{multline}

Hence the only difference between the simple iteration of $1\to2$ splittings eq.~\eqref{eq:it1to2} and 
the strongly-ordered limit of the triple-collinear splittings and phase space eq.~\eqref{eq:1to3so} is an extra factor of $y_1^{-2\epsilon}$ in the latter case. 

We now turn to a calculation of the various pieces involved.
Following eq.~\eqref{eq:nlo} we first consider the triple-collinear term 
\begin{equation}
\label{eq:universal}
\int d\Phi_3 \left(P_{1\to3}-P^{\text{s-o}}_{1\to3}\right) \mathcal{O}(x,z_i,\theta_{ij},\lambda).
\end{equation}
For the non-singlet case we use  $P_{1\to3} = \frac{\left(8\pi \alpha_s \mu^{2\epsilon}\right)^2}{s^2_{123}} C_F^2\langle \hat{P}^{\text{(ab)}}\rangle$, where $\langle\hat{P}^{\text{(ab)}}\rangle$ is given in Ref.~\cite{Catani:1999ss},
and since we work with $\theta_{13} >\theta_{23}$ we may drop the $\frac{1}{2!}$ symmetry factor in the definition of the triple-collinear splitting function.

As noted in Sec.~\ref{sec:nlo-considerations}, removing the strongly angular-ordered limit from the triple-collinear splitting function removes the collinear divergence as $\theta_{23} \to 0$ and all soft divergences, leaving only a single collinear divergence from a $1/\theta_{13}^2$ behaviour. This is the reason why, once divergences originating in strongly-ordered configurations are removed, the triple-collinear splitting function only leads to a pure $\alpha_s^2 L$ (NLL) enhancement.

To carry out the calculation for this piece we then note that, due to the finiteness of the integrand in the soft and collinear limits, the contribution from emissions recombined with the jet, requiring $v^2<\lambda^2$, gives no logarithm of $\lambda$, and so contributes only beyond NLL accuracy. 

The only possible contribution is then from a region where both emissions are outside the jet, i.e.\ a double-resolved configuration with $v_1^2, v_2^2 >\lambda^2$. Hence we obtain the contribution
\begin{equation}
\label{eq:piece-a}
\left(\frac{1}{\sigma_0} \frac{d\sigma}{dx}\right)^{(a)}=
\int d\Phi_3 \left(P_{1\to3}-P^{\text{s-o}}_{1\to3}\right) \delta(x-y_1 y_2) \Theta(v_1^2 >\lambda^2) \Theta(v_2^2>\lambda^2)\Theta(\theta_1^2>\theta_2^2).
\end{equation}
To NLL accuracy one may replace $\Theta(v_2^2 >\lambda^2)$ by unity.
The condition on the first emission may also be simplified to NLL accuracy to read $\Theta\left(\theta_{13}^{2}>\lambda^2\right)$, since including the energy dependence in the constraint gives rise to terms beyond NLL. We introduce $r=\theta_{23}^2/\theta_{13}^2$ and extract the leading $1/\theta_{13}^2$ behaviour of the integrand. Integrating over $\theta_{13}$ leads to the result
\begin{equation}
\label{eq:piece1}
\left(\frac{1}{\sigma_0} \frac{d\sigma}{dx}\right)^{(a)} = \left(\frac{C_F \alpha_s}{2\pi}\right)^2 L \, \mathcal{F}^{(a)}(x),
\end{equation}
where 
\begin{multline}
\left(\frac{C_F \alpha_s}{2\pi}\right)^2\mathcal{F}^{(a)}(x) = \frac{E^4}{(4\pi)^4}\,\frac{1}{\pi}\int dy_1\,dy_2\,d\theta_{12}^2\,dr\; y_1^3 y_2(1-y_2) (1-y_1)\,\delta(x-y_1y_2) \\
\times\left(P_{1\to3}-P^{\text{s-o}}_{1\to3}\right) \Delta^{-1/2} \Theta(\Delta) \Theta(r<1),
\end{multline}
with the splitting functions and $\Delta$ evaluated at $\epsilon=0$, $\theta_{13}=1$ and $\theta_{23}^2=r$.

The next contribution that needs to be computed is the piece involving the difference $\left(\int d\Phi_3 \, P_{1\to3}^{\text{s-o}} \mathcal{O}-\int d\Phi_2^2\, P_{1 \to 2}^2  \mathcal{O}\right).$ This gives a contribution
\begin{multline}
\left(\frac{\alpha_s}{2\pi}\right)^2 \left( \frac{\mu^2}{E^2} \right)^{2\epsilon} \left(1-\frac{\pi^2}{6}\epsilon^2 \right) \\\int dy_1\,dy_2 \left(y_1^{-4\epsilon}-y_1^{-2\epsilon} \right)(y_2(1-y_2) (1-y_1))^{-2\epsilon} p_{qq}(y_1,\epsilon) p_{qq}(y_2,\epsilon) \frac{d\theta_{13}^2}{\theta_{13}^{2(1+\epsilon)}} \frac{d\theta_{23}^2}{\theta_{23}^{2(1+\epsilon)}} \times \mathcal{O}.
\end{multline}
We note that the difference between the triple-collinear phase space and the iteration of the double-collinear phase space leads to the $y_1^{-4\epsilon}-y_1^{-2\epsilon}$ factor which vanishes in four dimensions ($\epsilon \to 0$). When both emissions are outside the jet there are no singularities that contribute, since a soft emission 2 does not change $x$, and hence this overall contribution vanishes as a power of $\epsilon$. There is also no collinear singularity in the larger angle $\theta_1$ and when the first emission becomes soft we have that $y_1 \to 1$, which also causes the above contribution to vanish. Hence the only possible contribution is from the region where emission 1 is outside the jet and emission 2 is within the jet, i.e.\ $v_1^2>\lambda^2$ and $v_2^2<\lambda^2$. Emission 2 being inside the jet can result in up to a $1/\epsilon^2$ divergence from the soft and collinear singularities associated with this emission. Coupled with the order $\epsilon$ difference in the phase-space factors, the above contribution produces a $1/\epsilon$ singularity in addition to finite contributions from the $\epsilon$ expansion. Owing to the presence of at most a $1/\epsilon$ divergence of the integral, we can drop the $\frac{\pi^2}{6} \epsilon^2$ term in the prefactor and write
\begin{multline}
\left(\frac{\alpha_s}{2\pi}\right)^2 \left( \frac{\mu^2}{E^2} \right)^{2\epsilon}  \int dy_1\,dy_2 \left(y_1^{-4\epsilon}-y_1^{-2\epsilon} \right)(y_2(1-y_2) (1-y_1))^{-2\epsilon} \\ \times\Theta(\theta_{13}^2>\theta_{23}^2) \Theta(v_1^2>\lambda^2) \Theta(v_2^2<\lambda^2)\, p_{qq}(y_1,\epsilon) p_{qq}(y_2,\epsilon) \frac{d\theta_{13}^2}{\theta_{13}^{2(1+\epsilon)}} \frac{d\theta_{23}^2}{\theta_{23}^{2(1+\epsilon)}} \times \delta(x-y_1).
\end{multline}
Further we can drop the condition $\Theta(v_2^2 <\lambda^2)$ by writing it as 
$1-\Theta(v_2^2>\lambda^2)$ and noting that the region $v_2^2 >\lambda^2$ regulates all singularities, giving only a contribution that vanishes as $\epsilon \to 0$.
The remaining integral is readily performed and combined with the virtual correction $\mathcal{V}_1(x,\epsilon)$. It coincides with the calculation presented in Ref.~\cite{Dasgupta:2021hbh} (see eqs.~(3.43) to (3.46) of Ref.~\cite{Dasgupta:2021hbh}, and ignore the $H_\text{fin}$ term which originates in the genuine triple-collinear region we already accounted for). 

We then obtain the contribution
\begin{equation}
\label{eq:dimregpiece}
\left(\frac{1}{\sigma_0} \frac{d\sigma}{dx}\right)^{(b)} = 
\left(\frac{C_F \alpha_s}{2\pi} \right)^2 \left(\frac{1+x^2}{1-x} \left(-3 \ln x+2 \operatorname{Li}_2 \left( \frac{x-1}{x} \right)-2\ln x \ln(1-x)\right) -1\right) L,
\end{equation}
where the $L$ arises as usual from the integral over $d\theta_{13}^2/\theta_{13}^2$ with the condition $\Theta(v_1^2 >\lambda^2)$, neglecting terms beyond NLL.

Finally we need a $C_F^2$ term from the gluon-splitting sub-channel giving identical quarks in the final state of a triple-collinear quark splitting. This contribution is also finite and universal and its analytic form is given by 
\begin{multline}
\label{eq:piece-c}
\left(\frac{1}{\sigma_0} \frac{d\sigma}{dx}\right)^{(c)} = 
2\left(\frac{C_F \alpha_s}{2\pi}\right)^2 L \biggl[\left(4x-\frac{7}{2}\right)
+\frac{5x^2-2}{2(1-x)}\ln x
\\
+\frac{1+x^2}{1-x}
\left(
\frac{\pi^2}{6}
-\ln x\ln(1-x)
-\operatorname{Li}_2(x)\right) \biggr],
\end{multline}
where the factor of two on the right-hand side accounts for the two contributing particles (quarks), which have identical $x$ distributions.

Assembling all contributions to the NLO kernel we obtain 
\begin{align}
\label{eq:all}
\left(\frac{1}{\sigma_0}\frac{d\sigma}{dx}\right)^{\text{NLL},2} &= \left(\frac{1}{\sigma_0}\frac{d\sigma}{dx}\right)^{(a)}+\left(\frac{1}{\sigma_0}\frac{d\sigma}{dx}\right)^{(b)}+\left(\frac{1}{\sigma_0}\frac{d\sigma}{dx}\right)^{(c)}+\delta\mathcal{F}(x;\kappa),
\end{align}
with $\delta\mathcal{F}(x;\kappa)$ given by eq.~\eqref{eq:b2msbarzgen2}.

To check the result against the expected structure in known cases we focus on a cut-off on the transverse momentum $k_{t,\min}$, for which $\kappa=1$. There we expect the result to agree with the known $\overline{\text{MS}}$ result $\left(\frac{C_F \alpha_s}{2\pi}\right)^2 L\,P_{qq}^{V(1)}$, where $C_F^2P_{qq}^{V(1)}$ is the $C_F^2$ part of $P^{(1),{\rm AP}}_{\rm NS}$, with $P_{qq}^{V(1)}$ given in Ref.~\cite{Ellis:1996mzs} by
\begin{multline}
\label{eq:msbar}
P_{qq}^{V(1)} = \frac{1+x^2}{1-x} \left[2 \ln x \ln(1-x) +\frac{3}{2} \ln x -2 \ln^2 x\right]\\-\left(\frac{7}{2}+\frac{3}{2}x \right)\ln x+\frac{1}{2} (1+x) \ln^2 x-5(1-x). 
\end{multline}

\begin{figure}
    \centering
    \includegraphics[width=0.8\textwidth]{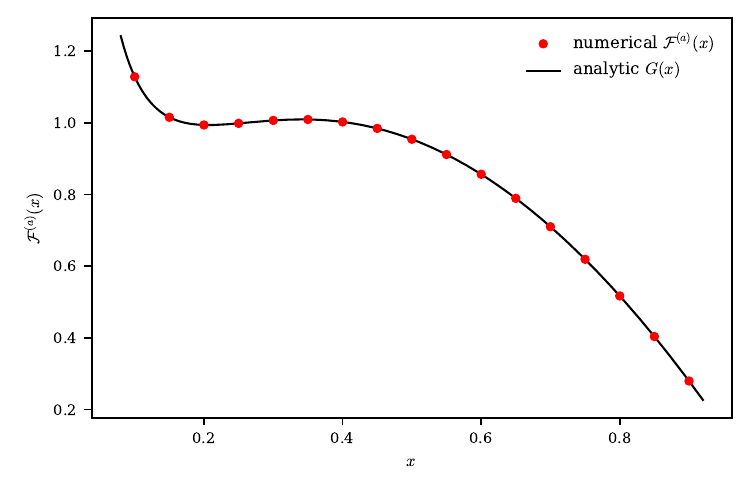}
    \caption{Comparison of the numerical evaluation of $\mathcal{F}^{(a)}(x)$ with the analytic result $G(x)$.}
    \label{fig:numerical-check}
\end{figure}

To see that our result is equivalent to the $\overline{\text{MS}}$ one, eq.~\eqref{eq:msbar}, we construct the difference 
\begin{align}
G(x) &= P_{qq}^{V(1)}
-\frac{1}{L}\left(\frac{2\pi}{C_F\alpha_s}\right)^2 \left(\left(\frac{1}{\sigma_0}\frac{d\sigma}{dx}\right)^{(b)}
+\left(\frac{1}{\sigma_0}\frac{d\sigma}{dx}\right)^{(c)}
+\delta\mathcal{F}(x;1)\right)
\nonumber\\
&= \frac{1}{6(-1+x)}
\Bigg[
2\left(-9(-1+x)^2+\pi^2(1+x^2)\right)
-3\ln x\left(4-4x
\right. \nonumber\\
&\qquad\left.
+4(1+x^2)\ln(1-x)+(-1+x^2)\ln x\right)
+12(1+x^2)\operatorname{Li}_2\left(\frac{-1+x}{x}\right)
\nonumber\\
&\qquad
-12(1+x^2)\operatorname{Li}_2(x)
\Bigg].
\end{align}
The function $G(x)$ given above coincides with our numerical evaluation of $\mathcal{F}^{(a)}(x)$, as we have verified. We plot the numerical evaluation of $\mathcal{F}^{(a)}(x)$ for various values of $x$ and, for comparison, the analytic function $G(x)$ in Fig.~\ref{fig:numerical-check}.

\bibliographystyle{JHEP}
\bibliography{biblio}

\end{document}